\documentclass[journal=jacsat,manuscript=article]{achemso}

\usepackage[version=3]{mhchem} 

\usepackage{natbib}
\usepackage{graphicx}
\usepackage[utf8]{inputenc}
\usepackage{mathptmx}
\usepackage{epsfig,amsopn}
\usepackage{graphicx}
\usepackage{amsmath,amssymb}
\usepackage{natbib,color}
\usepackage{braket}
\usepackage{float}
\usepackage{enumerate}
\usepackage[normalem]{ulem}
\usepackage{todonotes,comment}
\allowdisplaybreaks[1]
\usepackage[colorlinks=true, allcolors=blue]{hyperref}

\DeclareSymbolFont{operators}   {OT1}{cmr} {m}{n} 
\DeclareSymbolFont{letters}     {OML}{cmm} {m}{it} 
\DeclareSymbolFont{symbols}     {OMS}{cmsy}{m}{n}  
\DeclareSymbolFont{largesymbols}{OMX}{cmex}{m}{n}  
\SetSymbolFont{letters}     {bold}{OML}{cmm}{b}{it} 
\SetSymbolFont{symbols}     {bold}{OMS}{cmsy}{b}{n}  
\DeclareMathAlphabet{\mathcal}{OMS}{cmsy}{m}{n}

\def\bea{\begin{eqnarray}}
\def\eea{\end{eqnarray}}

\author{Jitin Rajoria}
\affiliation
{The Institute of Mathematical Sciences, CIT Campus, Taramani, Chennai 600113, India \& Homi Bhabha National Institute, Training School Complex, Anushakti Nagar, Mumbai 400094, India}
\author{Arnab Pal}
\affiliation
{The Institute of Mathematical Sciences, CIT Campus, Taramani, Chennai 600113, India \& Homi Bhabha National Institute, Training School Complex, Anushakti Nagar, Mumbai 400094, India}
\email{arnabpal@imsc.res.in}

\title[An \textsf{achemso} demo]
  {Intermittent Target Search on DNA with Broad Sliding-Time Distributions}

\abbreviations{IR,NMR,UV}

\begin{document}

\begin{abstract}
\noindent
We investigate the target search process by proteins locating specific target sites along DNA -- a phenomenon fundamental to biological functions such as gene regulation, transcription, replication, recombination, and gene-editing technologies. This process proceeds through a repetitive sequence of stochastic motions: consisting of one-dimensional (1D) sliding along the DNA contour, interspersed with detachment and three-dimensional (3D) excursions in the bulk, and then reattachment to a random location on DNA.  Recognizing this sequence of random events as analogous to the resetting processes widely studied in statistical physics, we employ a first-passage-renewal framework and derive general expressions for the mean, and fluctuations of the total search time, which do not depend on the detailed microscopic dynamics of either the 1D or 3D phases. Applying this framework to a generic anomalous and non-Markovian sliding process, we show that intermittent unbinding can always facilitate a search driven by sub-diffusion yielding a finite  optimal detachment rate. In contrast, ordinary diffusive sliding does not always exhibit such optimality; its advantage depends sensitively on the reattachment rate and the DNA contour length. Our analysis reveals a fluctuation inequality that links the variability and mean of the sliding time to the mean excursion time, thereby identifying the fundamental conditions under which the target search process becomes efficient. Notably, we find that broad distributions of sliding times emerge as a universal characteristic for optimal search efficiency—a feature emanating from the slow dynamics along the DNA. 
These results provide a unified theoretical framework connecting intermittent protein-DNA search for both Markovian and non-Markovian sliding mechanism, stochastic resetting, and fluctuation-controlled biological efficiency.
\end{abstract}

 \begin{tocentry}
 \includegraphics{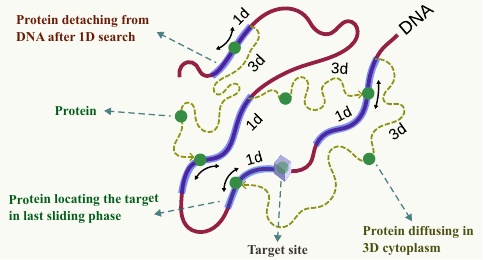}
 \end{tocentry}

\section{Introduction}

Biological processes involving target search on DNA, such as how transcription factors locate specific genes or how the CRISPR/Cas9 system identifies and eliminates foreign DNA in bacterial immunity, are fundamental to cellular functions \cite{bonomo2018physicist, bhaya2011crispr, jiang2017crispr, jones2017kinetics}. Transcription factors bind to specific regulatory regions on DNA, promoting or inhibiting the association of RNA polymerase and thereby modulating gene expression \cite{alberts2002molecular}. Likewise, in the bacterial immune system, when viral DNA is integrated into the bacterial genome, the Cas9 protein, guided by RNA, searches for the complementary foreign sequence and cleaves it, ensuring genomic integrity \cite{jones2017kinetics}. These cases exemplify protein–DNA recognition processes in which a protein must identify a functional binding site, typically only $\sim 10$–$30$ base pairs (bp, the unit of length along double-stranded DNA) in size \cite{browning2004regulation, wang2013promoter}, among roughly $10^{6}$–$10^{9}$ possible non-specific base pair sites along the genome. Despite the small size of these targets relative to the entire DNA and the complexities posed by chromatin organization and molecular crowding \cite{minton2001influence, konopka2006crowding, kuznetsova2014macromolecular}, proteins locate their sites with remarkable speed. Understanding how such efficient and reliable search is achieved has long been a central question in molecular biophysics. 

\begin{figure}[t]
  \centering
  \includegraphics[width=0.45\textwidth,height = 7.5cm]{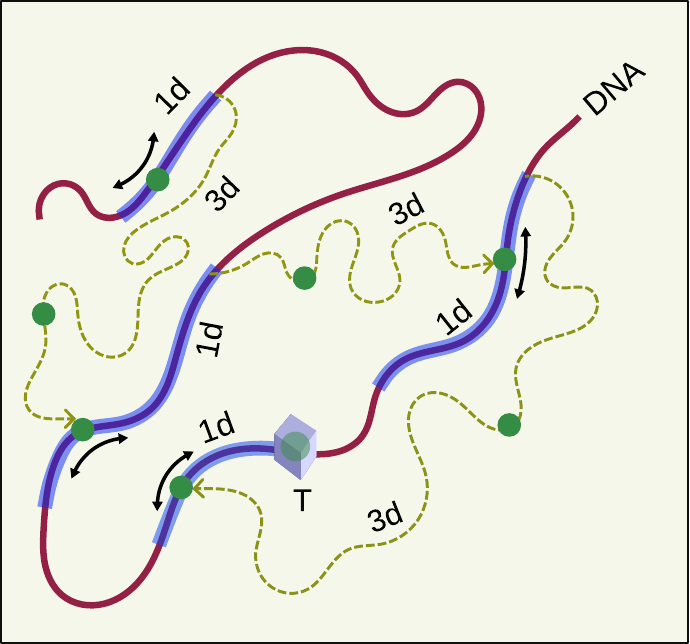}
  \caption{Schematic illustration of the target search process of a protein along the contour of a long DNA. The circle denotes the protein and the box represents the target site. The protein alternates between one-dimensional sliding along the DNA (solid line) and stochastic detachment followed by three-dimensional excursion in the cytoplasm (dashed line). After each 3D excursion, it reattaches to a random position on the DNA and resumes its search. This cycle repeats until the protein successfully locates the target. A circle–box pair indicates successful binding.}
  \label{fig:GeneralSchematic}
\end{figure}

Extensive research has sought to elucidate how DNA-binding proteins (DBPs) efficiently translocate along DNA to locate their specific target sites. If the search relied solely on 3D diffusion in solution, the classical
Smoluchowski rate for diffusion-limited reactions would be
$\sim 10^{8}\,\mathrm{M^{-1}s^{-1}}$ \cite{smoluchowski1917versuch}. However,
Riggs \emph{et al.} demonstrated in \emph{in vitro} experiments that the
\textit{lac} repressor locates its operator even faster, with an association
rate constant of $k_{\mathrm{a}} = 7\times10^{9}\,\mathrm{M^{-1}s^{-1}}$
\cite{riggs1970lac}. Expressed as a timescale, a second-order rate constant corresponds to a
characteristic association time $\tau \sim 1/(k_{\mathrm{a}} R)$ at repressor
concentration $R$. In those experiments, performed at
$R \sim 2.4\times10^{-12}\,\mathrm{M}$, the Smoluchowski bound would imply
$\tau \sim 1\,\mathrm{h}$, whereas the measured rate constant corresponds to
$\tau \sim 1\,\mathrm{min}$. It indicates that 3D diffusion alone cannot account for the observed kinetics \cite{riggs1970lac}. Richter and Eigen \cite{richter1974diffusion} argued that this excess rate
reflects not electrostatic steering but nonspecific binding of the repressor
to non-operator DNA followed by one-dimensional diffusion along the DNA. Subsequent studies suggested that DBPs additionally scan DNA via one-dimensional (1D) diffusion \cite{szczelkun1996recombination, shimamoto1999one, blainey2006base, wang2006single}, although extended sliding is limited by molecular crowding effects \cite{wenner1999crowding} and not a universal characteristic of DNA-binding proteins. Single-molecule experiments have established its role in the target-search mechanism of several transcription factors (e.g., LacI and p53), restriction endonucleases (e.g., EcoRV and BcnI), DNA repair enzymes (e.g., hOGG1 and Endonuclease V), and the CRISPR-associated nuclease Cas9~\cite{elf2007probing,tafvizi2008tumor,bonnet2008sliding,kostiuk2017dynamics,blainey2009nonspecifically,dunn2011single,globyte2019crispr}. A widely accepted and experimentally supported\cite{bonnet2008sliding, loverdo2009quantifying, elf2007probing, van2008dna} resolution is the facilitated diffusion mechanism, , whose central idea --
that reducing the dimensionality of the search accelerates it -- was introduced by Adam and Delbr\"uck \cite{adam1968reduction} before being developed into a quantitative theory by Berg, Winter and von Hippel \cite{ berg1981diffusion, winter1981diffusion, Berg3, von1989facilitated}. In this strategy, a protein alternates between 1D sliding while bound to DNA and 3D excursions through the surrounding medium before re-binding at another location, see Figure \ref{fig:GeneralSchematic}. Facilitated diffusion has been observed both \emph{in vivo} for the lac repressor \cite{hammar2012lac, elf2007probing, gowers2005measurement, liu2018visualizing} and \emph{in vitro} \cite{bonnet2008sliding, van2008dna}, and numerous studies have shown that this combined mode of motion dramatically accelerates the search process compared to purely 1D or 3D strategies \cite{mirny2009protein, sheinman2012classes, slutsky2004kinetics, coppey2004kinetics, lomholt2005optimal, eliazar2007searching, shvets2018mechanisms, kolomeisky2011physics, cherstvy2008protein, halford2004site, bauer2012generalized, klenin2006facilitated, sheinman2009effects}.

 Earlier works have proposed different modeling to capture such search dynamics. The problem of a protein searching an extended, rod-like DNA was formulated by Berg and Blomberg~\cite{berg1976association, berg1977association, berg1978association} and by Berg, Winter and von Hippel~\cite{berg1981diffusion}, who solved the diffusion problem in cylindrical geometry and computed the microscopic reassociation probability together with the effective association and dissociation rate constants. In particular, Coppey \emph{et al.} proposed a stochastic model in which a protein undergoes a series of one-dimensional (1D) diffusive moves along non-specific DNA sequences, interrupted by
3D excursions in solution, repeating this cycle until the specific target
sequence is reached. By modeling the 3D excursions as uncorrelated random
jumps, they recovered the analytic expression for the mean first-passage time as a function of the dissociation and re-association kinetics \cite{coppey2004kinetics}. Their analysis showed that the search time can be minimized at a finite dissociation rate, emphasizing that efficient localization requires an optimal balance between scanning nearby sites by sliding and relocating through 3D motion \cite{coppey2004kinetics}, also see \cite{benichou2011intermittent,mirny2009protein}. In a later work, Eliazar \textit{et al} developed a stochastic
framework for the facilitated search of a target site on a
\emph{circular} DNA strand by a parallel ensemble of enzymes, with each
enzyme alternating between one-dimensional local sliding along the strand
and random three-dimensional relocations through the surrounding medium \cite{eliazar2007searching}.
They derived closed-form
limiting distributions of the search duration for long strands across two
regimes -- single and massively parallel searches -- and for both
finite-mean and heavy-tailed 3D relocation times, and linear, Brownian, self-similar sliding processes showing how they can affect the 
search-time statistics.


 While Coppey \textit{et al}~\cite{coppey2004kinetics} obtained exact results for Brownian sliding, and Eliazar \textit{et al}~\cite{eliazar2007searching} identified optimal search behavior in asymptotic regimes of long DNA and large enzyme ensembles, the physical principle underlying this optimality has remained elusive. Eliazar \textit{et al}~\cite{eliazar2007searching} analyzed the role of detachment briefly for different relocation time and sliding processes case by case, but to the best of our knowledge, they did not uncover a unifying physical principle governing all such intermittent search processes. Moreover, existing analytical studies were largely restricted to normal diffusion, whereas anomalous or sub-diffusive protein motion—motivated by molecular crowding, trapping, and heterogeneous energy landscapes—has been explored primarily through numerical simulations~\cite{schotz2011target, marcovitz2013obstacles, brackley2013intracellular} and scaling analysis \cite{eliazar2007searching}. In realistic cellular environments, the dynamics can be significantly altered by various physical and biochemical constraints. For example, the presence of DNA-bound obstacles \cite{schotz2011target, marcovitz2013obstacles, ali1999growth, alberts2002molecular, nicodemi2009thermodynamic, pelletier2012physical, brackley2013intracellular} and macromolecular crowding in the cytoplasm \cite{cayley2004large, zimmerman1991estimation, alberts2002molecular, wenner1999crowding, minton2001influence, brackley2013intracellular, dey2019mechanism, liu2017facilitated, krepel2016mechanism} can substantially hinder protein mobility, leading in many situations to sub-diffusive behavior \cite{weiss2004anomalous, guigas2008sampling, brown1999measurement, banks2005anomalous, golding2006physical, hofling2013anomalous, punia2022theoretical}. In addition, various categories of waiting times can be obtained owing to broad spectrum of slowing down mechanisms in different systems \cite{sokolov2012models,bouchaud1990anomalous}. These deviations from normal diffusion indicate that a theoretical description confined to standard Brownian motion may overlook essential aspects of the search dynamics. This naturally raises the question: Can one develop a general, exactly solvable \& tractable model capable of describing the entire class of dynamical behaviors -- diffusive, sub -- diffusive, or otherwise -- that proteins may exhibit while searching along DNA?

Our work substantially extends the earlier studies in three important directions. First, we develop a general and analytically tractable framework that naturally incorporates a broad class of sliding dynamics, including non-Markovian anomalous processes, with Brownian motion recovered as a special case. Second, we derive a fluctuation inequality that identifies the physical conditions required for efficient intermittent search. Strikingly, this relation reveals that for the search to be optimal, the distribution of 1D sliding times must be broad or heavy-tailed, implying that large fluctuations in sliding are not a drawback but rather a fundamental ingredient enabling efficient search by necessitating timely detachment and relocation (see Fig. (\ref{fig:CVcurves})). In other words, this inequality  provides a physical interpretation of when and why intermittent search becomes advantageous. This relation further can yield a phase diagram that quantitatively delineates the parameter regimes where facilitated diffusion is advantageous. Finally, our analysis based on a renewal structure of the random times is model-independent and does not rely on asymptotic limits or specific microscopic dynamics in the formulation level (see, for instance, Eq. (\ref{eq: Renewal equation})). The search dynamics exhibit a natural renewal structure, akin to stochastic resetting, wherein a given system or a dynamics repeatedly restarts its exploration to complete a task \cite{evans2020stochastic,evans2011diffusion,pal2024random,pal2022inspection} or stochastically switches between the states or phases \cite{visco2010switching,gupta2020stochastic}. Leveraging the first-passage under resetting formalism developed in \cite{pal2017first,pal2020search,reuveni2014role}, we obtain general expressions for both the mean search time (which was also derived in \cite{coppey2004kinetics}) and its fluctuations.

For brevity, we outline the structure of the paper below. The Model setup and methods section introduces the generic target-search model on DNA and formulates the renewal structure underlying repeated sliding, detachment, three-dimensional excursions, and rebinding. Within this framework, we derive the distribution of the total search time through its moment-generating function and obtain general expressions for both the mean and fluctuations of the search time, without specifying the microscopic details of the sliding or excursion dynamics. In the Results and discussions section, we apply this formalism to a facilitated non-Markovian random-walk description of sliding on DNA. We first analyze the mean and fluctuations of the total search time for sub-diffusive sliding, showing how intermittent detachment can optimize both quantities, and then contrast this behavior with ordinary diffusive sliding, where optimality depends more sensitively on the reattachment rate and DNA length. We next identify the general condition for the emergence of optimal search behavior and express it through the \textit{fluctuation inequality} in Eq.~\eqref{CV-eq}, which clarifies the role of broad sliding-time distributions in efficient search. Finally, the Conclusion section summarizes the main findings.

In what follows, we use $f_\text{Z}(t)$,   $\langle Z^n \rangle$, and $\tilde{Z}(s)~\equiv~\langle e^{-sZ}\rangle$ to denote, respectively, the probability density function, $n$-th order expectation, and Laplace transform  or moment generating function of a non-negative random variable $Z$.

\section{Model setup and methods}
\subsection*{A generic model of target search on DNA}
\begin{figure}[t]
  \centering
  \includegraphics[width=\textwidth]{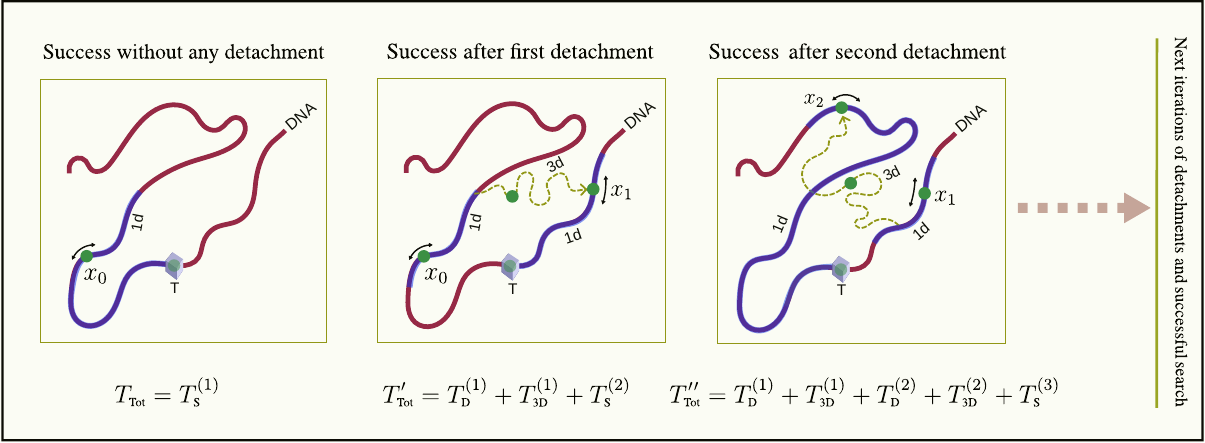}
  \caption{Schematic representation of the target search process as described by Eq. \eqref{eq: Renewal equation}. The protein begins its search at position $x_0$. If it finds the target without detaching from the DNA, the search is successful and ends (leftmost box), with total time $T_{\text{\tiny Tot}}=T_{\text{\tiny S}}^{(1)}$. If the protein fails to find the target, it detaches after time $T_{\text{\tiny D}}^{(1)}$, undergoes a 3D excursion of duration $T_{\text{\tiny 3D}}^{(1)}$, and rebinds at a new random position $x_1$ on the DNA. A new search begins after the detachment. If the target is found in this round, the total search time $T_{\text{\tiny Tot}}'=T_{\text{\tiny D}}^{(1)} + T_{\text{\tiny 3D}}^{(1)} + T_{\text{\tiny S}}^{(2)}$ (middle box). In the rightmost box, we show another representative trial where the protein finds the target after two detachment events: it detaches after $T_{\text{\tiny D}}^{(2)}$, makes another 3D excursion of duration $T_{\text{\tiny 3D}}^{(2)}$, and binds at a new position $x_2$, repeating the process. In this case, the total search time is $T_{\text{\tiny Tot}}''=T_{\text{\tiny D}}^{(1)} + T_{\text{\tiny 3D}}^{(1)} + T_{\text{\tiny D}}^{(2)} + T_{\text{\tiny 3D}}^{(2)} + T_{\text{\tiny S}}^{(3)}$. This is the repetitive renewal structure of the random search time $T_{\text{\tiny Tot}}$ as used in Eq. (\ref{eq: Renewal equation}), where $T_{\text{\tiny Tot}}', T_{\text{\tiny Tot}}'',\ldots$ are independent and identical copies of the total search time emanating from different search realizations. In the diagram, circles represent the protein, box denotes the target site, and a circle–box pair indicates successful binding.}
  \label{fig:Renewalschematic}
\end{figure}

A generic target search process on DNA involves two different motions of protein: 1D sliding and 3D excursions. It can be further divided into three distinct kinetic phases (Fig.~\ref{fig:GeneralSchematic}): sliding trajectory of the protein which terminates into detachment from the DNA before target localization; subsequent three-dimensional excursion of the protein in the surrounding medium followed by reattachment to the DNA; and the sliding of the protein along the DNA strand which eventually leads to the localization of target, and we call it a successful event. These events can be characterized by the random durations of  detachment $T_{\text{\tiny D}}$, 3D excursion $T_{\text{\tiny 3D}}$, and one successful event $T_{\text{\tiny S}}$ in which target has been found  (Fig.~\ref{fig:Renewalschematic}).  In each attempt after binding on DNA, two outcomes are possible: (i) the protein locates the target with a characteristic time which we are denoting as $T_{\text{\tiny S}}$ (a successful event), or (ii) it dissociates from the DNA after a time 
$T_{\text{\tiny D}}$. Crucially, the protein remains in a sliding state along the DNA in both cases. The motion is continuously governed by sliding dynamics. The distinction between the two kinetic phases is on the outcome of a given search attempt: a ``successful'' phase corresponds to target localization prior to dissociation, while a ``dissociation/unsuccessful'' phase corresponds to detachment before target finding. 
At this stage, we make no assumptions regarding the distributions of these times, which collectively determine the experimentally observable search or binding time ($T_{\text{\tiny Tot}}$)—the time it takes a single molecule to locate the specific target site on DNA. We assume that the target can only be located through 1D sliding along the DNA, and not via the 3D excursions. The biological motivation for this assumption lies in the relative size of the target compared to the entire DNA. Typically, the target consists of only 10–30 base pairs\cite{browning2004regulation, wang2013promoter} among millions of base pairs present on the DNA. As a result, the fraction of the DNA corresponding to the target is extremely small, and the probability of directly locating the target via 3D motion from the cytoplasm is expected to be low. Therefore, most binding events are supposed to occur at nonspecific sites, after which the protein locates the target through one-dimensional sliding combined with intermittent 3D excursions. This assumption has been followed in Refs.~\cite{coppey2004kinetics, benichou2011intermittent} as well. Fig. \ref{fig:GeneralSchematic} illustrates that the target is ultimately located during the sliding phase. We also assume that the target acts as a perfectly reactive site, meaning that as soon as the protein reaches the target, the reaction occurs instantaneously. This is valid when the target recognition process and binding to target are much faster than the 1D sliding. The target site is a high-affinity binding site. The initial conditions for every new start are random and uniformly distributed. We further assume that the 3D excursions are independent of the departure and arrival points. This restriction reflects the physical constraint that, during 3D diffusion, the protein typically re-associates with the DNA at random locations rather than specifically at the target site. In realistic systems, however, a 3D excursion can retain spatial memory of the detachment position\cite{kolesov2007gene, pulkkinen2013distance}. A short excursion may cause the protein to reattach close to the site from which it detached, whereas a longer excursion may lead to binding at a more distant position. Therefore, the detachment and reattachment positions can, in general, be correlated. Such correlations could be incorporated through a conditional rebinding distribution that depends explicitly on the detachment position and the excursion time. In the present work, we consider the fully decorrelated limit, in which the protein reattaches independently at a uniformly distributed position, to obtain an analytically tractable description.

We assume that, at $t=0$, the protein is bound to the DNA and initiates sliding from a randomly chosen non-specific site. 
As discussed earlier, during each sliding attempt, the protein either locates the target or dissociates from the DNA. In the leftmost panel of Fig.~\ref{fig:Renewalschematic}, the protein successfully finds the target during the first attempt. In this case, the total search time is given by $T_{\text{\tiny Tot}} = T_{\text{\tiny S}}^{(1)}$, provided that $T_{\text{\tiny S}}^{(1)} < T_{\text{\tiny D}}^{(1)}$. Alternatively, the protein may dissociate before locating the target if  $T_{\text{\tiny D}}^{(1)} \leq T_{\text{\tiny S}}^{(1)}$. It then undergoes a 3D excursion for a duration $T_{\text{\tiny 3D}}^{(1)}$ before rebinding to the DNA at a random non-specific site. In the second attempt, the protein again has two possibilities. If it finds the target, as shown in the middle panel, the total search time becomes
$ T_{\text{\tiny Tot}} = T_{\text{\tiny D}}^{(1)} + T_{\text{\tiny 3D}}^{(1)} + T_{\text{\tiny S}}^{(2)},$ with the condition $T_{\text{\tiny S}}^{(2)} < T_{\text{\tiny D}}^{(2)}$. If, however, the protein dissociates again before finding the target, the process repeats, as illustrated in the rightmost panel. For example, if the target is found in the third attempt, the total search time is $T_{\text{\tiny Tot}} = T_{\text{\tiny D}}^{(1)} + T_{\text{\tiny 3D}}^{(1)} + T_{\text{\tiny D}}^{(2)} + T_{\text{\tiny 3D}}^{(2)} + T_{\text{\tiny S}}^{(3)}
$. Invoking this renewal structure, where each binding event initiates an independent and statistically identical search attempt, the process can be expressed considering  two possible routes of search: uninterrupted 1D sliding or sliding-detachment-excursion-reattachment and renewal of search. Therefore, the total random search time $ T_{\text{\tiny Tot}}$ can be calculated in the following way~\cite{reuveni2014role,pal2017first,eliazar2007searching}
\begin{align}
    T_{\text{\tiny Tot}} = 
    \begin{cases}
        T_{\text{\tiny S}}, &\text{if } \hspace{0.1cm}  T_{\text{\tiny S}} < T_{\text{\tiny D}} \\
        T_{\text{\tiny D}} + T_{\text{\tiny 3D}} + T_{\text{\tiny Tot}}^{'}, & \text{if } \hspace{0.1cm}  T_{\text{\tiny D}} \leq T_{\text{\tiny S}}
    \end{cases}
    \label{eq: Renewal equation}
\end{align}
where 
$T_{\text{\tiny Tot}}^{'}$ is is an identical and independent copy of $T_{\text{\tiny Tot}}$. Successive search attempts may begin from different binding positions. Before averaging over these positions, $T_{\text{\tiny Tot}}$ and $T_{\text{\tiny Tot}}^{'}$ therefore depend on different starting positions. However, every binding position is sampled independently from the same distribution [in this case, uniform -- see Eq. (\ref{Eq: Laplace transform for FD})] along the DNA. Therefore, after averaging over the random attachment position, each new search attempt has the same statistical properties as the original one. The 3D excursion also removes memory of the preceding attempt.

The above renewal equation can be interpreted in the following way: if the protein is able to find the target site without any detachment, the search therein ends (top row); otherwise the protein detaches from the DNA, completes a 3D excursion and reattaches to another location on DNA following which the search renews (bottom row). 
For the former event (a successful event), the timescales should satisfy the condition $T_{\text{\tiny S}}< T_{\text{\tiny D}}$ which occurs with the following success probability 
\begin{align}
    q=\text{Prob}(T_{\text{\tiny S}}< T_{\text{\tiny D}}),
    \label{Success Probability}
\end{align}
while the latter events (detachments) occur with a complementary probability 
$1-q$. Note that $q$ is often denoted as the committor in the chemical reactions \cite{berezhkovskii2021distributions,berezhkovskii2013diffusion}. Notably, each renewal of the search process does not preserve any memory of the preceding search attempt. Throughout this work, we assume that the detachment and the ensuing 3D excursion–reattachment dynamics are independent of the protein’s position at the moment of detachment or reattachment. Situations where such spatial dependencies become relevant can still be incorporated by explicitly embedding them into the time scales $ T_{\text{\tiny D}}$ or $ T_{\text{\tiny 3D}}$ within the renewal equation (\ref{eq: Renewal equation}); the renewal structure remains valid as long as no memory is carried over between consecutive search trials.

\begin{figure}[H]
  \centering
  \includegraphics[width=\textwidth]{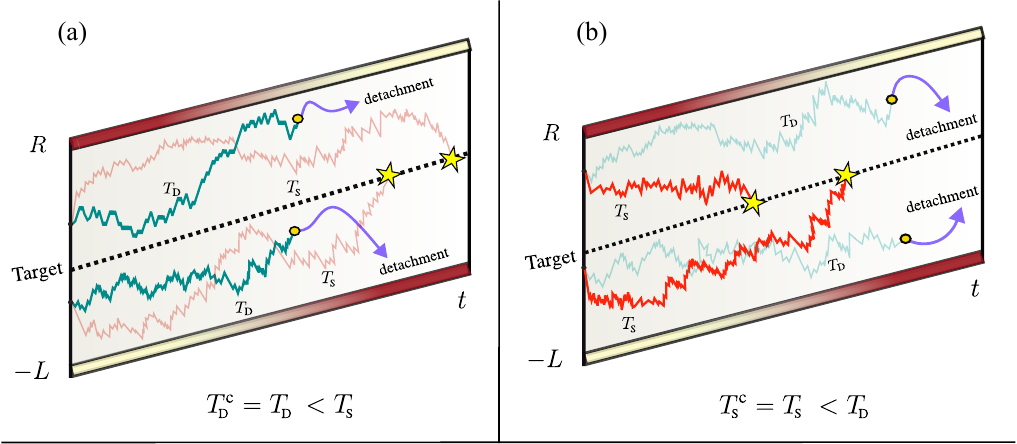} 
 \caption{A schematic illustrating the stochastic conditional times. The figure depicts several possible protein trajectories in space–time as the protein moves within the domain bounded by $-L$ and $R$. Each path represents a distinct realization of the search process. The dashed horizontal line indicates the target location, which remains fixed throughout the dynamics. Panel (a) illustrates the definition of the conditional time $T_{\text{\tiny D}}^{\text{c}}$. Two representative trajectories are shown starting from $t = 0$. In the first (green), the protein undergoes a detachment event at time $T_{\text{D}}$, while in the second (light red), the protein locates the target (indicated by a yellow star) at time $T_{\text{\tiny S}}$. In this example, $T_{\text{D}} < T_{\text{S}}$, meaning detachment occurs before the target is found. Another realization  (panel (a) below) satisfying the same condition, $T_{\text{D}} < T_{\text{S}}$, is also depicted. By averaging over all such trajectories in which detachment precedes target encounter, one obtains the conditional time $T_{\text{\tiny D}}^{\text{c}}$.  Similarly, panel (b) shows realizations in which the protein reaches the target before any detachment occurs. In these trajectories, the sliding event (red curve) leading to target encounter happens at time $T_{\text{\tiny S}}$, while the corresponding detachment event (light green curve) would have occurred later, so that $T_{\text{\tiny S}} < T_{\text{D}}$. Averaging over all such trajectories yields the conditional time $T_{\text{\tiny S}}^{\text{c}}$, as defined in the main text. Together, the conditional times from panels (a) and (b), combined with their appropriate probability weights, form the basis for constructing the full distribution of the total search time.} 
  \label{fig:Conditionaltimeschematic}
\end{figure}

 It should be emphasized that the times appearing in the two branches of Eq.~\eqref{eq: Renewal equation} are conditional namely
 \begin{align}
T_{\text{\tiny{S}}}^{\text{c}} &\equiv \{\, T_{\text{\tiny S}} \mid T_{\text{\tiny S}} < T_{\text{\tiny D}} \,\}, \\
T_{\text{\tiny{D}}}^{\text{c}}   &\equiv \{\, T_{\text{\tiny D}} \mid T_{\text{\tiny D}} \leq T_{\text{\tiny S}} \,\}.
\end{align}
 Once a branch has been selected, the actual time spent on that branch is conditional. Thus, the upper branch represents a successful event with $T_{\text{\tiny S}}^{\text{c}}$, where `c' represents the condition that $T_{\text{\tiny S}}<T_{\text{\tiny D}}$ and hence a completion, while the lower branch depicts a detachment event with $T_{\text{\tiny D}}^{\text{c}}$, conditioned on $T_{\text{\tiny D}}\leq T_{\text{\tiny S}}$ followed by 3D excursion and reattachment.  
 We have added a schematic in Fig.~\ref{fig:Conditionaltimeschematic} to visually explain these conditional times while the analytical expressions for their respective distributions are given in Appendix D.

\subsection*{Distribution of total search time}

Obtaining the full distribution $f_{T_{\text{\tiny Tot}}}(t)$ directly in the time domain is a considerably 
harder task, since the underlying sliding dynamics of the protein can be complex—depending on 
the DNA structure, energy landscape heterogeneities, macromolecular crowding, and the nature 
of the diffusive process itself. However, the renewal structure of the process allows us to write 
a compact and exact expression for the Laplace transform of the total search time distribution without specifying any dynamics. 
The renewal structure makes the Laplace transform a natural and powerful tool here: since each 
cycle—sliding, detachment, 3D excursion, and rebinding—involves a sequence of independent 
random time intervals, their convolutions in time become simple products in Laplace space. 
Conditioning on the two possible outcomes of each sliding attempt and applying the law of total 
expectation, the moment generating function (MGF) 
takes the form (a similar expression was also obtained in \cite{coppey2004kinetics,eliazar2007searching})
\begin{align}
    \widetilde{T}_{\text{\tiny Tot}}(\alpha)  \equiv 
\langle e^{-\alpha T_{\text{\tiny Tot}}} \rangle & = \int_{0}^{\infty} dt\, e^{-\alpha t } f_{T_{\text{\tiny Tot}}}(t)  
= \frac{q \hspace{0.1cm} \widetilde{T}_{\text{\tiny S}}^{\text{c}}(\alpha)}{\big[1-(1-q)\hspace{0.1cm}\widetilde{T}_{\text{\tiny D}}^{\text{c}}(\alpha)\,\widetilde{T}_{\text{\tiny 3D}}(\alpha)\big]},
    \label{eq:MGF-1D+3D}
\end{align}
where a formal derivation is provided in Appendix A. Once the MGF is known, all moments of 
the total search time follow directly via
\begin{align}
    \langle T_{\text{\tiny Tot}}^{n} \rangle = \left.(-1)^{n} \frac{d^n \widetilde{T}_{\text{\tiny Tot}}(\alpha)}{d\alpha^n}\right|_{\alpha=0}.
    \label{eq:moments}
\end{align}
Despite the difficulty of inverting the Laplace transform to recover the full time-domain 
distribution, this representation remains highly useful. The small-$\alpha$ expansion of 
$\widetilde{T}_{\text{\tiny Tot}}(\alpha)$ directly encodes the large-time behavior of the 
distribution, providing access to the long-time asymptotics of the search process without 
requiring a full inversion. Furthermore, all moments of $T_{\text{\tiny Tot}}$ can be 
systematically extracted through successive differentiation, making the MGF a powerful 
and practical tool for characterizing the full statistics of the search process.

\subsection*{Mean and fluctuations of the search time: general expressions}

We now use the Laplace-space expression in Eq.~\eqref{eq:MGF-1D+3D} to obtain the mean and fluctuations of the total search time. Taking the first derivative with respect to $\alpha$ and then setting $\alpha\to0$, we obtain
\begin{align}
    \langle T_{\text{\tiny Tot}} \rangle
    = (\langle N \rangle +1) \langle \min(T_{\text{\tiny S}},T_{\text{\tiny D}})\rangle
    + \langle N \rangle \langle T_{\text{\tiny 3D}}\rangle.
    \label{eq: average Tot time first equation}
\end{align}
The first term represents the contribution from the sliding intervals, while the second term accounts for the 3D excursions. The quantity $\langle N \rangle = \frac{1-q}{q}$ is the average number of detachment events. A formal derivation is given in the Appendix B.  We recognize that the quantity $\langle \min(T_{\text{\tiny S}}, T_{\text{\tiny D}}) \rangle=q \langle T_{\text{\tiny S}}^{\text{c}} \rangle + (1-q) \langle T_{\text{\tiny D}}^{\text{c}} \rangle$. Here, $\min(T_{\text{\tiny S}},T_{\text{\tiny D}})$ denotes the minimum of two times $T_{\text{\tiny S}}$ and $T_{\text{\tiny D}}$. It reflects the duration of a single DNA-bound attempt, which ends either when the target is found by sliding or when the protein detaches from the DNA, whichever occurs first. Thus, its average combines the successful sliding branch and the unsuccessful detachment branch, weighted by their respective probabilities. Similarly, differentiating Eq.~\eqref{eq:MGF-1D+3D} twice and taking the limit $\alpha\to0$ gives
\begin{align}
    \langle T_{\text{\tiny Tot}}^2 \rangle
    &= \left(1+\langle N\rangle\right)\langle \min(T_{\text{\tiny S}},T_{\text{\tiny D}})^2\rangle
    + \langle N\rangle\left[\langle T_{\text{\tiny 3D}}^2\rangle
    +2\langle T_{\text{\tiny 3D}}\rangle^2\langle N\rangle\right] \nonumber\\
    &\quad + 2\sigma_{\text{\tiny N}}^2\left\{
    \langle T_{\text{\tiny 3D}}\rangle\langle T_{\text{\tiny D}}^{\text{c}}\rangle
    + \langle \min(T_{\text{\tiny S}},T_{\text{\tiny D}})\rangle
    \left[\langle T_{\text{\tiny 3D}}\rangle+\langle T_{\text{\tiny D}}^{\text{c}}\rangle\right]
    \right\}.
    \label{eq: second moment}
\end{align}
A formal derivation is presented in Appendix C. The moments $\langle \min(T_{\text{\tiny S}},T_{\text{\tiny D}})\rangle$ and $\langle \min(T_{\text{\tiny S}},T_{\text{\tiny D}})^2\rangle$ are subsequently expressed through the associated time densities in Appendix D. The fluctuation in the total search time is quantified by the standard deviation
\begin{align}
    \sigma_{\text{\tiny Tot}}
    = \left[\langle T_{\text{\tiny Tot}}^2\rangle
    -\langle T_{\text{\tiny Tot}}\rangle^2\right]^{1/2}.
    \label{eq: sigma total main}
\end{align}
It should be emphasized that the renewal structure pertains to the independence of successive search attempts and assumes that those are memory-less at the level of complete cycles. This assumption is justified by the fact that, upon detachment from the DNA and subsequent rebinding, the protein effectively loses memory of its previous trajectory, thereby initiating a new search attempt with identical statistical properties. This should not be confused with the underlying dynamics within each attempt, which can, in general, be non-Markovian (as studied here). 
The motion during a single attempt may, in principle, exhibit memory effects, such as subdiffusive behavior. The renewal assumption only necessitates that such memory is reset between successive binding events, ensuring independence at the level of complete search cycles.

\section*{Results and discussions}

We will demonstrate in this section, by taking facilitated sub-diffusion and diffusion as the representative cases, that the detachment process plays a dual role: it not only decreases the mean search time but can also optimally suppress the fluctuations around this mean, leading to a more reliable search process. In other words, controlled detachment can serve as an effective regulatory mechanism that balances speed and precision in target search.

So far, our analysis has remained general, without specifying the precise nature of the different motion along the DNA and in the surrounding. We now focus on a more specific and biologically relevant search process. In particular, the sliding phase is assumed to be an anomalous process, during which the protein moves along the DNA without detachment until it either finds the target or escapes at a stochastic detachment rate $\lambda_1$. Upon detachment, the protein undergoes a 3D excursion, which we model as a rate process characterized by a constant reattachment rate $\lambda_2$. However, the 3D motion in a crowded cellular environment may, in reality, exhibit non-trivial or anomalous transport features due to macromolecular crowding \cite{minton2001influence, dey2019mechanism, liu2017facilitated, krepel2016mechanism}, the rate-process assumption for the binding or association has been widely used in the literature and provides a reasonable first-order description \cite{coppey2004kinetics,slutsky2004kinetics}. 

To move forward, we will assume that detachment is a Poisson process such that detachment times are exponentially distributed with a constant detachment rate (denoted by $\lambda_1$), i.e., $f_{\tiny{T_{\text{\tiny D}}}}(t)= \lambda_1 e^{-\lambda_1t}$. This assumption has been widely adopted in previous theoretical studies \cite{coppey2004kinetics, lu2024target, hachmo2023conditional, benichou2011intermittent, sheinman2012classes}. Each detachment event of the protein from the DNA can be viewed as a barrier-crossing process that separates the bound (sliding) and unbound (3D diffusive) states \cite{sheinman2012classes}. A closely related analogy exists in chemical kinetics, where the breaking of a molecular bond requires surmounting an activation barrier \cite{eyring1935activated, saveant1993electron}. The residence time in the bound state is characterized by an effective rate constant. By the same reasoning, protein–DNA detachment can be modeled as a thermally activated process. Consequently, the duration a protein remains bound to DNA before detachment is assumed to follow a single exponential distribution \cite{perez1995yeast, markossian2004assay, sheinman2012classes} with rate $\lambda_1$, reflecting the Arrhenius nature of such barrier-crossing events. 

Under this  assumption, the success probability is simply the Laplace transform of the sliding-time distribution evaluated at the detachment rate (see Eq. (\ref{eqapp:q-der}) in Appendix E)
\begin{align}
    q=\int_{0}^{\infty}dt~ \text{Prob}(T_{\text{\tiny S}} <  t)~f_{T_{\text{\tiny D}}}(t)=\widetilde{T}_{\text{\tiny S}}(\lambda_1).
    \label{success prob}
\end{align}
Thus, when the 3D excursions are also modeled as rate processes with mean $1/\lambda_2$, the general expression for the mean total search time reduces to
\begin{align}
    \langle T_{\text{\tiny Tot}} \rangle
    = \left[\frac{1-\widetilde{T}_{\text{\tiny S}}(\lambda_1)}{\widetilde{T}_{\text{\tiny S}}(\lambda_1)}\right]
    \left(\frac{1}{\lambda_1}+\frac{1}{\lambda_2}\right).
    \label{eq: Mean time after exponential dist}
\end{align}
The fluctuation can also be written directly in terms of the same Laplace transform and its derivative. Using $\langle T_{\text{\tiny 3D}}^2\rangle=2/\lambda_2^2$, we obtain
\begin{align}
        \sigma_{\text{\tiny Tot}}^2 &= \frac{1- \widetilde{T}_{\text{\tiny S}}(\lambda_1)^2}{ \widetilde{T}_{\text{\tiny S}}(\lambda_1)^2}\left(\frac{1}{\lambda_1^2}+ \frac{1}{\lambda_2^2}\right)
        + \frac{1- \widetilde{T}_{\text{\tiny S}}(\lambda_1)}{ \widetilde{T}_{\text{\tiny S}}(\lambda_1)^2}\frac{2}{\lambda_1 \lambda_2}
        +  \frac{2}{\widetilde{T}_{\text{\tiny S}}(\lambda_1)^2} \left(\frac{1}{\lambda_1}+ \frac{1}{\lambda_2}\right) \frac{d \widetilde{T}_{\text{\tiny S}}(\lambda_1)}{d \lambda_1}.
        \label{eq: var for exponential detachment LT}
\end{align}
These relations show that, once $\widetilde{T}_{\text{\tiny S}}(\lambda_1)$ is known for a given sliding dynamics, both the mean and fluctuations of the intermittent search process follow immediately. We have calculated the moments $\langle \min(T_{\text{\tiny S}},T_{\text{\tiny D}})\rangle$ and $\langle \min(T_{\text{\tiny S}},T_{\text{\tiny D}})^2\rangle$ in Appendix E.

\begin{figure}[t]
  \centering
  \includegraphics[width=\textwidth]{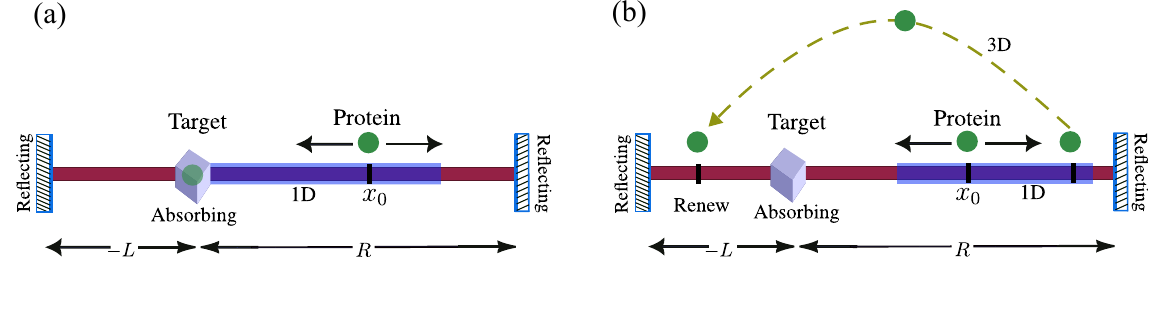}
  \caption{Search model where a protein can slide along a one-dimensional DNA segment of total length $L+R$ to locate a target site. The target site (box) at the origin is represented as an absorbing boundary, while the two ends of the DNA act as reflecting boundaries that confine the protein’s motion. Panel (a) indicates an event where the protein successfully detects the target while sliding. On the other hand, as shown on the panel (b), the protein can occasionally detach from the DNA, representing an unbinding event. Once detached, the search process effectively resets: the protein rebinds at a new, randomly chosen position along the DNA and resumes its search for the target. The shaded regions in both the panels indicate the extent of one dimensional sliding. 
   }
  \label{fig:UnderlyingModel}
\end{figure}

\subsection*{Non-Markovian anomalous process as the sliding mechanism}

In this framework, the DNA is modeled as a one-dimensional domain bounded by reflecting walls at  $x = -L$  and  $x = R$, giving it an effective total length of $L + R$. The specific target site is located at $x = 0$ and treated as a point-like absorbing site, which can be detected only during the one-dimensional sliding motion of the protein. Direct binding to the target from three-dimensional excursions is not permitted. Once the protein encounters the target, the search process terminates.

The search begins from a random initial position  $x_0$  along the DNA. The protein slides along the DNA, searching for the target; if unsuccessful, it detaches, undergoes a three-dimensional excursion, and subsequently reattaches at a new random position to resume the search. The whole model is illustrated in Fig.~\ref{fig:UnderlyingModel}. This results in a sliding process with intermittent detachment and reattachment events—mechanistically analogous to stochastic resetting. 

To describe anomalous sliding more explicitly, we adopt the celebrated continuous-time random-walk (CTRW) framework \cite{klafter2011first,metzler2000random,metzler2014anomalous,sokolov2012models} for the one-dimensional motion along DNA, in which the protein performs a sequence of microscopic jumps followed by waiting for random times. Within this CTRW framework, the microscopic jumps and waiting times (the intervals for which the protein remains stationary at a DNA site before sliding to a neighboring location) are treated as independent and identically distributed random variables, and the waiting-time statistics are encoded in the density $\psi(t)$. The Markovian limit corresponds to an exponential waiting-time distribution, while deviations from this form naturally generate memory effects. In particular, the long-time dynamics is controlled by the tail of the density, or equivalently the small-$\alpha$ behavior of its Laplace transform $\widetilde{\psi}(\alpha)$, which distinguishes different dynamical classes and determines whether the motion remains effectively diffusive or becomes sub-diffusive~\cite{klafter2011first, metzler2000random, metzler2014anomalous,sokolov2012models,bouchaud1990anomalous}. The sub-diffusive class, where waiting-time distribution has a diverging mean waiting time (and therefore also a diverging second moment and so on), is identified in the following way \cite{klafter2011first}
\begin{align}
 \psi(t) \underset{t \to \infty}{\sim} \frac{1}{t^{\gamma+1}}, ~~\text{or equivalently,}~~    \widetilde{\psi}(\alpha) \underset{\alpha \to 0}{\sim}
        1-c\,\alpha^{\gamma}
    \label{eq:subdiffusion-waiting-time-classes}
\end{align}
where $0<\gamma<1$ and $c$ is a positive constant whose value depends on the specific form of the waiting-time distribution. These distributions generate sub-diffusive dynamics so that the mean squared displacement $\langle x^2(t) \rangle \sim t^{\gamma}$ is slower than diffusion \cite{klafter2011first,sokolov2012models}.

To incorporate these effects at the level of the stochastic dynamics, we replace the ordinary diffusion equation by a non-Markovian evolution equation for the probability density function for the protein to be at position $x$ at time $t$ given that it had started its search from the initial position $x_0$ at time $t=0$ with a memory kernel \cite{klafter2011first, metzler2000random, metzler2014anomalous,mendez2022nonstandard,mendez2025occupation}
\begin{equation}
    \frac{\partial P(x,t|x_0,0)}{\partial t}=\frac{\epsilon^2}{2} \int_{0}^{t}dt'\, M(t-t')\frac{\partial^2 P(x,t'|x_0,0)}{\partial x^2},
    \label{eq:subdiffusion-1D}
\end{equation}
where $\epsilon^2$ is the variance of the microscopic jump distribution. The continuum description is valid under the assumption that the characteristic jump length $\epsilon$ is much smaller than the length of the DNA. The memory kernel is directly related to the waiting time distribution in Laplace space as \cite{klafter2011first, metzler2000random, metzler2014anomalous,mendez2022nonstandard,mendez2025occupation}
\begin{equation}
    \widetilde{M}(\alpha)=\frac{\alpha\,\widetilde{\psi}(\alpha)}{1-\widetilde{\psi}(\alpha)}.
    \label{eq:kernel-waiting-time-relation}
\end{equation}
This kernel-based description provides a natural coarse-grained framework for anomalous sliding. When the waiting-time distribution is narrow, one approaches a deterministic motion. The broad waiting-time distributions, especially those with heavy tails, naturally generate long memory and hence sub-diffusive transport. 

Biologically, these memory effects may arise from transient trapping at nonspecific binding sites~\cite{slutsky2004kinetics, mirny2009protein}, pauses induced by local sequence heterogeneity~\cite{slutsky2004kinetics, mirny2009protein}, obstruction by other DNA-bound proteins\cite{schotz2011target, marcovitz2013obstacles, ali1999growth, alberts2002molecular, nicodemi2009thermodynamic, pelletier2012physical, brackley2013intracellular}, and macromolecular crowding in bulk\cite{cayley2004large, zimmerman1991estimation, alberts2002molecular, wenner1999crowding, minton2001influence, brackley2013intracellular, dey2019mechanism, liu2017facilitated, krepel2016mechanism}. Notably, the speed-stability paradox suggests that the  nonspecific protein-DNA interactions favor rapid sliding, whereas stable target recognition requires sufficiently strong and sequence-sensitive interactions. One proposed resolution is that the protein switches between a mobile ``search'' conformation, in which it interacts relatively weakly with DNA, and a more strongly bound ``recognition'' conformation, in which it can inspect the local sequence and bind specifically to the target. Such conformational switching improves recognition but can also introduce pauses and thereby slow the effective sliding dynamics \cite{ zhou2011rapid, marcovitz2011frustration}. 

In our case, because the system is confined, Eq.~\eqref{eq:subdiffusion-1D} has to be supplemented with the following boundary conditions
\begin{align}
    \left. \frac{\partial P(x,t|x_0,0)}{\partial x} \right|_{x=-L,R} &= 0, \\
    \left. P(x,t|x_0,0) \right|_{x=0} &= 0,
\end{align}
and the initial condition $\left. P(x,t|x_0,0) \right|_{t=0} = \delta(x-x_0)$, where $x_0$ is chosen uniformly along the DNA. The reflecting conditions $\left. \frac{\partial P(x,t|x_0,0)}{\partial x} \right|_{x=-L,R} = 0$  set the probability flux to zero at the chain ends $x=-L$ and $x=R$, so that a sliding protein cannot escape through the endpoints and remains on the segment until it either detaches or
locates the target. The condition $ \left. P(x,t|x_0,0) \right|_{x=0} = 0$, by contrast, implies that the target is assumed to be a perfectly reacting and localized site, so that the search terminates upon first arrival. This implies that the current is non-zero and the $P(x,t|x_0,0)$ must vanish. 

The sliding-time distribution $f_{T_{\text{\tiny S}}}(t|x_0)$ can then be computed by standard methods. After taking the Laplace transform of Eq.~\eqref{eq:subdiffusion-1D}, we obtain the following differential equation:
\begin{align}
    \frac{d^{2} \widetilde{P}(x,\alpha)}{dx^2} - \frac{2\,\alpha}{\epsilon^2\,\widetilde{M}(\alpha)}\widetilde{P}(x,\alpha) = -\frac{2\,\delta(x-x_0)}{\epsilon^2\,\widetilde{M}(\alpha)}
    \label{eq:subdiffusion-laplace-equation}
\end{align}
where $\alpha$ is the Laplace variable. After employing the boundary conditions on the solution of the above differential equation, we obtain an exact expression for the probability distribution, which in turn produces the survival probability $Q(x_0,t)=\int_{-L}^R dx~P(x,t|x_0,0)$ given by the following in Laplace space (see Appendix F for the derivation)
\begin{align}
    \widetilde{Q}(x_0, \alpha) = 
    \begin{cases}
       \frac{1}{\alpha}\bigg[1- \frac{\cosh[\beta_{\alpha}\,(L+x_0)]}{\cosh(\beta_{\alpha}\,L)}\bigg], &\text{if } -L\leq x_0 < 0, \\
       \frac{1}{\alpha}\bigg[1- \frac{\cosh[\beta_{\alpha}\,(R-x_0)]}{\cosh(\beta_{\alpha}\, R)}\bigg], &\text{if } 0 < x_0 \leq R,
    \end{cases}
    \label{eq:subdiffusion-survival}
\end{align}
where 
\begin{align}
    \beta_{\alpha} = \sqrt{\frac{2\,\alpha}{\epsilon^2\,\widetilde{M}(\alpha)}} = \sqrt{\frac{2(1-\widetilde{\psi}(\alpha))}{\epsilon^2\,\widetilde{\psi}(\alpha)}}. 
    \label{eq:beta equation}
\end{align}
One can now use the relation between the sliding time density and the survival probability namely $f_{T_{\text{\tiny S}}}(t) = -\frac{\partial Q(x_0, t)}{\partial t}$ from the first-passage theory \cite{redner2001guide}. In Laplace space, this reads as
\begin{equation}
    \widetilde{T}_{\text{\tiny S}}(\lambda_1, x_0) = \int_0^\infty dt~e^{-\lambda_1 t}~ f_{T_{\text{\tiny S}}}(t) dt =1-\lambda_1\,\widetilde{Q}(x_{0},\lambda_1),
    \label{eq:subdiffusion-LT-relation}
\end{equation}
which can be computed using Eq. (\ref{eq:subdiffusion-survival}) by replacing $\alpha \to \lambda_1$. 


After averaging over the initial condition \(x_0\), assumed to be uniformly distributed along the DNA, the Laplace transform of probability density of the time associated with the successful sliding events reads as
\begin{equation}
  \widetilde{T}_{\text{\tiny S}}(\lambda_1) = \frac{1}{L+R}\int_{-L}^{R}\,dx_0\, \widetilde{T}_{\text{\tiny S}}(\lambda_1, x_0)  = \frac{ \tanh\left(\beta_{\lambda_1}\,L \right) + \tanh\left(\beta_{\lambda_1}\,R \right) }{\beta_{\lambda_1}\,(L+R)}.
  \label{Eq: Laplace transform for FD}
\end{equation}
Substituting the above expression into Eq.~\eqref{eq: Mean time after exponential dist}, we obtain the mean total search time
\begin{align}
    \langle T_{\text{\tiny Tot}} \rangle = \left(\frac{1}{\lambda_1} + \frac{1}{\lambda_2} \right) \left[\frac{\beta_{\lambda_1}\, (L+R)}{ \tanh\left(\beta_{\lambda_1}\,L \right) + \tanh\left(\beta_{\lambda_1}\,R \right) }-1 \right]
    \label{eq:subdiffusion-mean-total-time}.
\end{align}
where $\beta_{\lambda_1}$ explicitly depends on the waiting time distribution and thus can characterize generic anomalous processes. 
Similarly, we can write an expression for the fluctuations using Eq.~\eqref{eq: var for exponential detachment LT}, but due to its lengthy form, we prefer not to explicitly mention that here.\\

\begin{figure}[H]
  \centering
  \includegraphics[width=\textwidth]{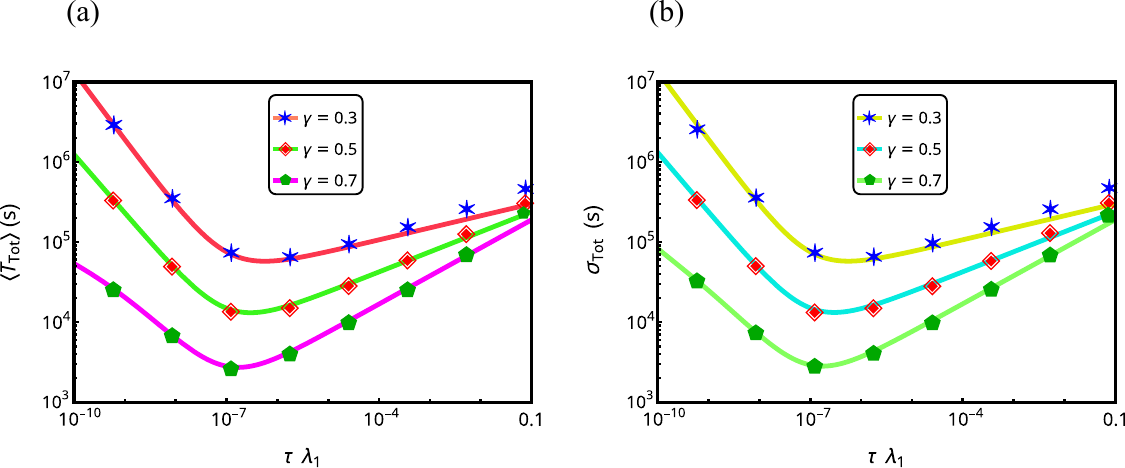}
  \caption{Mean and fluctuations of the total search time with Mittag-Leffler waiting-time statistics for sub-diffusive sliding. Panel (a) shows the mean total search time $\langle T_{\text{\tiny Tot}}\rangle$ as a function of the dimensionless detachment parameter $\lambda_1\tau$, while panel (b) shows the corresponding standard deviation $\sigma_{\text{\tiny Tot}}$. The different curves correspond to $\gamma=0.3, \,0.5$ and $0.7$. The parameters are fixed at $\lambda_2=0.01~\mathrm{s}^{-1}$, $\epsilon=5~\mathrm{bp}$, $\tau=10^{-5}~\mathrm{s}$, and $L=R=15000~\mathrm{bp}$. The non-monotonic behavior indicates that an optimal detachment rate can minimize both the mean search time and its fluctuations. The parameters $\epsilon$ and $\tau$ are chosen such that the effective diffusive scale $\epsilon^2/(2\tau)$ lies within the experimentally reported range of 1D diffusion constants, $10^5$-$10^6\,\mathrm{bp^2/s}$~\cite{wang2006single}.}
  \label{fig:mean-std-subdiffusive}
\end{figure}

\subsubsection*{Sub-diffusive search}

The quantity $\beta_{\lambda_1}$ incorporates the contribution of the waiting-time statistics. As a specific example of anomalous waiting-time statistics, we consider the Mittag-Leffler (ML) waiting-time distribution which has been widely used in the theory of  continuous-time random walks \cite{metzler2000random,klafter2011first,sokolov2012models,metzler2014anomalous}. It is given by 
\begin{align}
    \psi(t) = \frac{t^{\gamma-1}}{\tau^{\gamma}} E_{\gamma,\gamma}\!\left(-\frac{t^{\gamma}}{\tau^{\gamma}}\right),~~\text{with}~~0<\gamma\leq 1
    \label{eq:ML-PDF}
\end{align}
where $E_{\mu,\eta}(z)=\sum_{n=0}^{\infty}\frac{z^n}{\Gamma(\mu n+\eta)}$. The quantity $\tau$ can be considered as a fixed microscopic timescale that controls the dispersion of Mittag-Leffler distribution. The Laplace transform for the ML distribution is given by $\widetilde{\psi}(\alpha) = \frac{1}{1+(\alpha\tau)^{\gamma}}$. In the small-$\alpha$ limit, this becomes $\widetilde{\psi}(\alpha)\simeq 1-(\alpha\tau)^{\gamma}$ and immediately we identify $c$ in Eq.~\eqref{eq:subdiffusion-waiting-time-classes} as $c=\tau^{\gamma}$. Substituting this form into Eq.~\eqref{eq:beta equation} gives $\beta_{\lambda_1} = \frac{\sqrt{2}}{\epsilon}\,(\lambda_1\,\tau)^{\frac{\gamma}{2}}$. 


In Fig.~\ref{fig:mean-std-subdiffusive}(a) and Fig.~\ref{fig:mean-std-subdiffusive}(b), we present the variation of the mean total search time, $\langle T_{\text{\tiny Tot}} \rangle$, and the fluctuation, $\sigma_{\text{\tiny Tot}}$, respectively, as a function of the dimensionless detachment parameter $\lambda_1\tau$. The parameter $\lambda_1\tau$ characterizes the dynamical regime of the facilitated sub-diffusive process, where $1/\lambda_1$ denotes the mean residence time of the protein on DNA. In the regime $\lambda_1\tau \ll 1$, the protein typically undergoes many sliding events before detachment, so that the search is governed by DNA-bound sliding interrupted by occasional 3D excursions. As $\lambda_1\tau$ approaches unity, the mean detachment time becomes comparable to the characteristic Mittag-Leffler waiting time, leading to detachment after only a few jumps. For $\lambda_1\tau > 1$, the search dynamics become increasingly dominated by repeated three-dimensional rebinding rather than genuine one-dimensional sliding, a regime not captured by the present theoretical framework. Consequently, the analysis is restricted to the physically relevant regime $\lambda_1\tau \leq 1$.

For the sub-diffusive case, we consider three representative values, $\gamma=0.3,\,0.5,$ and $0.7$. Smaller values of $\gamma$ correspond to stronger sub-diffusion, reflecting increasingly heterogeneous and trap-dominated motion along the DNA energy landscape. The parameters $\epsilon$ and $\tau$ are chosen such that the effective diffusive scale $\epsilon^2/(2\tau)$ lies within the experimentally reported range of 1D diffusion constants (mentioned in the next section), $10^5$-$10^6\,\mathrm{bp^2/s}$~\cite{wang2006single}. We set $\epsilon=5\,\mathrm{bp}$, so that after each waiting event the protein typically makes a local jump over a length scale of a few base pairs. We choose $\tau = 10^{-5}\,\mathrm{s^{-1}}$.  Fig.~\ref{fig:mean-std-subdiffusive} shows that both the mean total search time and its fluctuations exhibit a non-monotonic dependence on the detachment rate.  $\langle T_{\text{\tiny Tot}}\rangle$ varies non-monotonically with the dimensionless detachment parameter $\lambda_1\tau$: at very small $\lambda_1$, the protein remains bound for long times and explores the DNA locally, leading to a large mean search time. Conversely, when $\lambda_1$ is large, it detaches too frequently before performing an effective sliding search—the protein spends excessive time in the bulk. Between these two limits, an optimal detachment rate exist where intermittent unbinding balances slow local exploration along DNA with relocation through 3D excursions. 

\begin{figure}[H]
  \centering
  \includegraphics[width=0.55\textwidth]{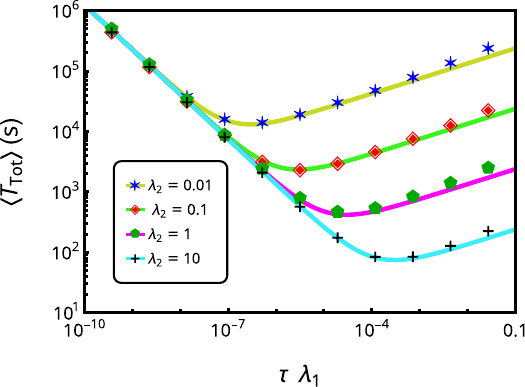}
 \caption{Mean total search time $\langle T_{\text{\tiny Tot}}\rangle$ as a function of the dimensionless detachment parameter $\lambda_1\tau$ for different reattachment rates $\lambda_2$ in the sub-diffusive regime. The parameters are fixed at $\gamma=0.5$, $\epsilon=5~\mathrm{bp}$, $\tau=10^{-5}~\mathrm{s}$, and $L=R=15000~\mathrm{bp}$. Increasing $\lambda_2$ reduces the minimum search time and makes the optimal detachment behavior more pronounced, since the mean 3D excursion time $1/\lambda_2$ becomes shorter. The parameters $\epsilon$ and $\tau$ are chosen such that the effective diffusive scale $\epsilon^2/(2\tau)$ lies within the experimentally reported range of 1D diffusion constants, $10^5$-$10^6\,\mathrm{bp^2/s}$~\cite{wang2006single}.}
  \label{fig:mean-differ-lambda2}
\end{figure}

Figure~\ref{fig:mean-differ-lambda2} further illustrates how the reattachment rate $\lambda_2$ controls the optimal behavior of the mean total search time in the sub-diffusive regime. Increasing $\lambda_2$ lowers the minimum of the mean total search time because a larger $\lambda_2$ corresponds to a shorter mean 3D excursion time, $1/\lambda_2$, and therefore reduces the cost of detachment. This trend shows that faster reattachment makes intermittent relocation more beneficial for sluggish sliding dynamics. The location and depth of the minima depend on $\lambda_2$.

\subsubsection*{Diffusive search}
One can reach the diffusion limit by taking $\gamma=1$ into Eq. (\ref{eq:ML-PDF}) which corresponds to an exponential waiting-time distribution, namely $\psi(t)=\frac{1}{\tau}e^{-t/\tau}$, where $\tau$ now represents the mean waiting time. Generically, this would also classify the dynamical processes of Markovian nature. Substituting its Laplace transform, given by $\widetilde{\psi}(\alpha)=\frac{1}{1+\alpha\tau}$, into Eq.~\eqref{eq:beta equation} yields
\begin{align}
    \beta_{\lambda_1} = \sqrt{\frac{2\left(1-\widetilde{\psi}(\lambda_1)\right)}{\epsilon^2\widetilde{\psi}(\lambda_1)}}
    = \sqrt{\frac{2\lambda_1\tau}{\epsilon^2}}.
\end{align}
In the continuum limit, where $\epsilon$ and $\tau$ are small, the ratio $D=\epsilon^2/(2\tau)$ remains finite and it can be identified as the effective 1D diffusion constant. Therefore, $\beta_{\lambda_1}=\sqrt{\lambda_1/D}$. Thus, ordinary diffusive search is recovered from exponentially distributed microscopic waiting times. Substituting $\beta_{\lambda_1}=\sqrt{\lambda_1/D}$ into Eq.~\eqref{eq:subdiffusion-mean-total-time} recovers the mean total search time presented by Coppey \emph{et al.} for ordinary facilitated diffusion \cite{coppey2004kinetics}. In the present notation, this result reads
\begin{align}
    \langle T_{\text{\tiny Tot}} \rangle = \left(\frac{1}{\lambda_1} + \frac{1}{\lambda_2} \right) \left[\frac{(L+R)\sqrt{\lambda_1/D}}{ \tanh\left(L\sqrt{\lambda_1/D}\right) + \tanh\left(R\sqrt{\lambda_1/D}\right) }-1 \right].
    \label{eq:coppey-mean-total-time}
\end{align}

\begin{figure}[H]
  \centering
  \includegraphics[width=\textwidth]{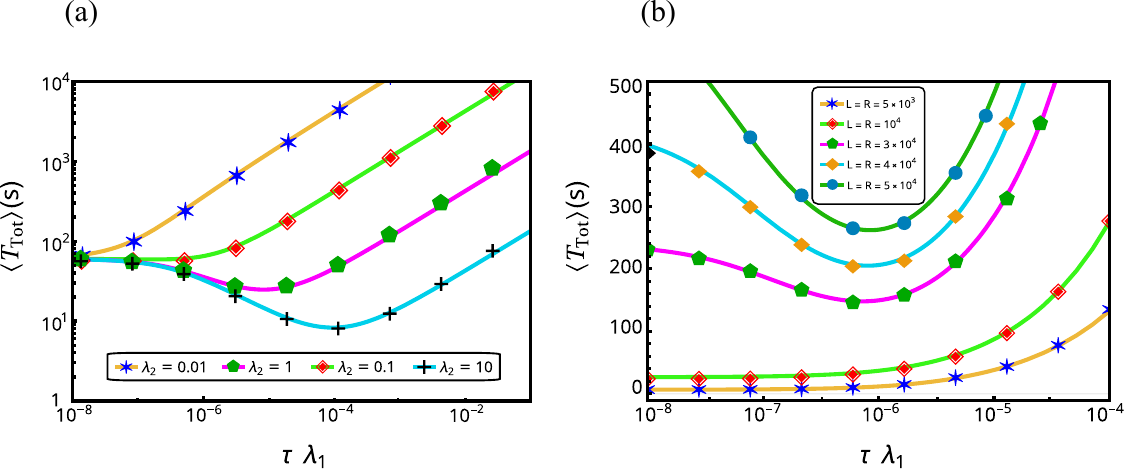}
  \caption{Mean total search time for ordinary diffusive sliding as a function of the detachment rate. The figure illustrates how the emergence of an optimal detachment rate is controlled by the balance between the 1D sliding time scale, the 3D excursion time scale $1/\lambda_2$, and the DNA contour length. The parameters are fixed at $\gamma=1$, $\epsilon=5~\mathrm{bp}$, and $\tau=10^{-5}~\mathrm{s}$. In panel (a), the DNA length is fixed at $L=R=15000~\mathrm{bp}$, while the reattachment rate $\lambda_2$ is varied. The curve with $\lambda_2=0.01~\mathrm{s^{-1}}$ does not exhibit an optimum, whereas minima appear for $\lambda_2=0.1,\,1,\,10~\mathrm{s^{-1}}$: the minimum for $\lambda_2=0.1~\mathrm{s^{-1}}$ is shallow and therefore not clearly visible on the plotted scale. In panel (b), the reattachment rate is fixed at $\lambda_2=0.1~\mathrm{s^{-1}}$, while the DNA length is varied. The curves for $L=R=5\times10^3~\mathrm{bp}$ and $L=R=10^4~\mathrm{bp}$ remain monotonic and therefore show no optimum, whereas longer DNA lengths display an optimal detachment rate. The parameters $\epsilon$ and $\tau$ are chosen such that the effective diffusive scale $\epsilon^2/(2\tau)$ lies within the experimentally reported range of 1D diffusion constants, $10^5$-$10^6\,\mathrm{bp^2/s}$~\cite{wang2006single}.}
  \label{fig:mean-diffusion-lambda2-length}
\end{figure}

Figure~\ref{fig:mean-diffusion-lambda2-length} summarizes the corresponding behavior for ordinary diffusive sliding. Figure~\ref{fig:mean-diffusion-lambda2-length} shows the mean total search time for ordinary diffusive sliding as a function of the detachment rate $\lambda_1$. In Fig.~\ref{fig:mean-diffusion-lambda2-length}(a), the DNA length is kept fixed at $L=R=15000~\mathrm{bp}$ and the reattachment rate $\lambda_2$ is varied, whereas in the Fig.~\ref{fig:mean-diffusion-lambda2-length}(b) $\lambda_2=0.1~\mathrm{s^{-1}}$ is kept fixed and the DNA length is varied. For the diffusive limit considered here, $\gamma=1$ with $\epsilon=5~\mathrm{bp}$ and $\tau=10^{-5}~\mathrm{s^{-1}}$, giving an effective 1D diffusion constant $D=\epsilon^2/(2\tau)=1.25\times10^6~\mathrm{bp^2/s}$.

Unlike sub-diffusive sliding, ordinary diffusion does not always display an optimal detachment rate; depending on the reattachment rate and DNA length, the mean search time may either develop a clear minimum or simply increase monotonically without a minimum. Faster reattachment, i.e., larger $\lambda_2$, lowers the cost of each 3D excursion and can therefore make a minimum in $\langle T_{\text{\tiny Tot}}\rangle$ more pronounced(left panel). The plot also shows that the DNA length controls how beneficial detachment is: for longer DNA, pure 1D exploration becomes increasingly costly, so intermittent relocation can reduce the search time more effectively. For shorter DNA or slow reattachment, detachment may provide only a weak advantage, or may even become unfavorable.

Although previous works demonstrated optimal search behavior for specific models, they did not identify the fundamental principle governing its emergence. For instance, Eliazar \textit{et al.} analyzed the role of detachment for several specific search scenarios, including fast and slow relocation, as well as deterministic and Brownian sliding. While their study established optimal behavior within particular models, they did not uncover a unifying physical principle. This naturally leads to a more fundamental question: given an arbitrary sliding mechanism, can one determine, from its intrinsic dynamics alone, whether intermittent detachment will be beneficial? More importantly, does there exist a universal dynamical signature that distinguishes efficient intermittent search from inefficient ones, and can such a signature be quantified? In the next section, we formulate this condition  and show that it is governed by a coefficient-of-variation ($CV$) inequality.


\section*{The fluctuation inequality: condition for the emergence of optimal search behavior}
The composite DNA-target search mechanism combining 1D sliding and intermittent 3D excursions have been demonstrated to be kinetically optimal, offering a compelling explanation for their prevalence in biological contexts \cite{hachmo2023conditional}. This suggests that living systems, through evolutionary refinement, have naturally evolved to exploit a synergistic interplay between 1D sliding along DNA and 3D excursions through the cellular milieu, thereby benefiting from the detachment. 
 
We claim that if the detachment has to reduce the search time, then mathematically the following condition should hold
\begin{align}
     \left.\frac{d \langle  T_{\text{Tot}} \rangle}{d\lambda_1}\right|_{\lambda_{1}\to 0} < 0. 
     \label{eq:slope}
\end{align}
This inequality indicates that the slope of the $\langle  T_{\text{Tot}} \rangle$ curve as a function of detachment rate $\lambda_1$ must be negative in the limit $\delta \lambda_1 \to 0$ implying that the introduction of an arbitrarily small detachment rate in search process, $\delta\lambda_1$, results in a net reduction of the mean total search time taken by protein to find the target. 

For instance, we compute the slope in the case of sub-diffusive dynamics from Eq. (\ref{eq:subdiffusion-mean-total-time}) and find
\begin{align}
\frac{\partial \langle T_{\rm Tot}\rangle}{\partial \lambda_1}\bigg|_{\lambda_1\to0} \sim
\frac{2\tau^\gamma}{\epsilon^2}
\frac{L^3+R^3}{3(L+R)}
(\gamma-1)\,
\lambda_1^{\gamma-2}<0.
\label{eq:slope-small-lambda}
\end{align}
since in the 
sub-diffusive regime $0 < \gamma < 1$, thus $\gamma - 1 < 0$.  
This reflects the fact that even an infinitesimally 
small detachment of protein from the DNA provides a reduction in the mean search time as illustrated in Fig.~\ref{fig:mean-std-subdiffusive}(a), effectively rendering an optimality in the mean search time.
 
\begin{figure}[t]
  \centering
  \includegraphics[width=\textwidth]{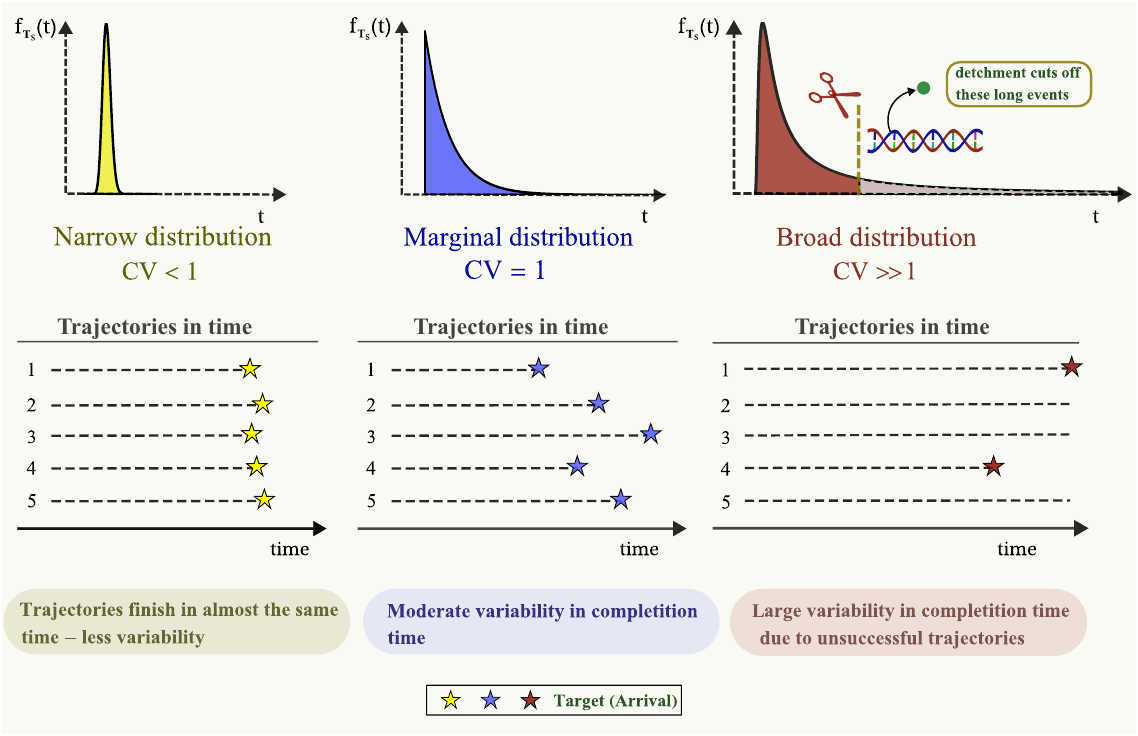}
  \caption{Graphical illustration of sliding time distributions for different coefficient of variation, $CV$. The three representative cases, $CV<1$, $CV=1$, and $CV>>1$, demonstrate how increasing $CV$ broadens the distribution and enhances the weight of rare, long-time events. For $CV<1$, the distribution is narrowly peaked. The case $CV=1$ is marginal and usually stems from simple exponential distribution. In contrast, the $CV>>1$ case corresponds to a highly dispersed distribution with a pronounced long-time tail, indicating substantial temporal variability and a higher probability of rare, exceptionally large values of $T_s$. Representative successful events in time are shown in the respective bottom panels. Intermittent detachment can curtail the prolonged trajectories stemming from $CV >>1$, thus expediting the overall search mechanism.}
  \label{fig:CVcurves}
\end{figure}

This conclusion, however, does not necessarily extend to ordinary diffusive dynamics. As seen from Fig.~\ref{fig:mean-diffusion-lambda2-length}(a) and Fig.~\ref{fig:mean-diffusion-lambda2-length}(b), the diffusive case need not exhibit an immediate decrease of the mean search time upon introducing detachment. When the underlying sliding dynamics has finite first and second moments, Eq.~\eqref{eq:slope} can be recast as an inequality that provides a more precise criterion for identifying the class of search processes that benefit from detachment. Rewriting Eq.~\eqref{eq:slope} in the following way
\begin{align}
    \lim_{\delta\lambda_1\to 0^{+}}
    \frac{\langle T_{\text{\tiny Tot}}(\lambda_1=\delta\lambda_1)\rangle
    - \langle T_{\text{\tiny Tot}}(\lambda_1=0)\rangle}{\delta\lambda_1} < 0,
    \label{eq:detachment-benefit-slope}
\end{align}
yields 
\begin{equation}
    \langle T_{\text{\tiny Tot}}(\delta\lambda_1\rightarrow0) \rangle < \langle T_{\text{\tiny Tot}}(\lambda_1=0) \rangle.
    \label{eq:  first inequality}
\end{equation}
It states that an inclusion of a small detachment rate $\delta \lambda_1$ can reduce $\langle T_{\text{\tiny Tot}}(\lambda_1=0) \rangle=\langle T_{\text{\tiny S}} \rangle$, which is the average time taken by a protein to locate its specific target site on the DNA when the detachment process (i.e., the 3D excursion) is \textit{completely absent} i.e., the protein performs a purely one-dimensional (1D) sliding motion along the DNA strand without ever dissociating into the surrounding medium and finds the target.
Applying the inequality \eqref{eq: first inequality} in Eq. \eqref{eq: Mean time after exponential dist} and after a linear response calculation (see Appendix G), we arrive at the following relation

\begin{equation}
    CV^2 > 1 + \frac{2 \langle T_{\text{\tiny 3D}} \rangle}{\langle T_{\text{\tiny S}} \rangle},
    \label{CV-eq}
\end{equation}
where $CV = \frac{\left[\langle T_{\text{\tiny S}}^2 \rangle - \langle T_{\text{\tiny S}}\rangle^2\right]^{1/2}}{\langle T_{\text{\tiny S}} \rangle} $, a ratio between the fluctuation and the mean of the sliding time, is known as the coefficient of variation. Since this is a measure of statistical dispersion which estimates the fluctuations of a random variable around its mean, we call inequality~\eqref{CV-eq} a \textit{fluctuation inequality} or a \textit{$CV$-criterion}. A larger coefficient of variation $(CV)$ signifies a broader sliding time distribution, reflecting enhanced variability and stronger stochastic fluctuations, whereas a smaller $CV$ corresponds to a narrower, less dispersed distribution. This interpretation is illustrated schematically in Fig.~\ref{fig:CVcurves}, where increasing $CV$ progressively broadens the distribution of the sliding time reflecting possible long-time tail or the presence of multiple pathways.

 Several comments are in order now. 
 First, the inequality~\eqref{CV-eq} tells us that for detachment to be beneficial, the $CV$ for the underlying successful sliding time ($T_{\text{\tiny S}}$) needs to be greater than unity plus a ratio involving the mean 3D excursion time ($\langle T_{\text{\tiny 3D}} \rangle $), and the mean successful sliding time ($\langle T_{\text{\tiny S}} \rangle$). Quite remarkably, the relation relies only upon the mean and fluctuations of the sliding time and the 3D excursion time, and not on the higher order metric. Moreover, we have not assumed any specific form for sliding dynamics or the 3D excursion while doing the derivation, thus the inequality remains robust to any underlying stochastic dynamics as long as these two measures are finite. Second, we would like to elucidate the implications of this fluctuation inequality in real physical scenarios. As discussed previously, the protein dynamics along the DNA could significantly slow down due to the heterogeneous energy landscape along the DNA, where the presence of kinetic traps or sequence-dependent binding heterogeneities \cite{ slutsky2004kinetics, sheinman2012classes, lange2015dynamics}  can transiently immobilize the protein, effectively slowing down the search process during the sliding phase \cite{mirny2009protein, brackley2012facilitated}. 
 Consequently, both the mean sliding time and its fluctuations are enhanced, giving rise to multi-timescale or heavy-tailed sliding-time distributions, which may be well approximated by multi-exponential or power-law forms \cite{moffitt2010methods}. These scenarios naturally satisfy the fluctuation inequality~\eqref{CV-eq}, since the left-hand side, characterized by a high $CV$, dominates as long as the 3D excursion times remain finite and relatively well-behaved. This discussion resonates with the earlier findings on the nature of local scanning mechanism by Eliazar \textit{et al} \cite{eliazar2007searching}. In particular, it was found that for linear scanning i.e., a drifted 1D sliding motion, detachment is not really useful -- this also reconciles with our findings as $CV<1$ for deterministic dynamics and thus the fluctuation inequality~\eqref{CV-eq} can not be satisfied. On the other hand, for the case of sliding mechanism controlled by diffusion and fractional Brownian motion for long DNA, detachment remains useful in certain cases as was pointed out in Ref.~\cite{eliazar2007searching} and that is in concurrence with our findings as well. In the case of sub-diffusive search as discussed here, the sliding time distribution has a heavy tail and thus the $CV$ is divergent, satisfying the inequality (\ref{CV-eq}). Henceforth, for the sub-diffusive case, we always find the detachment to be useful as was also conferred by Eq. (\ref{eq:slope-small-lambda}). Thus, our overall claim that broad distributions of sliding times are fingerprints of efficient target search on DNA can be reasoned within a broad class of dynamics.
 
\begin{figure}[t]
  \centering
  \includegraphics[width=0.55\textwidth]{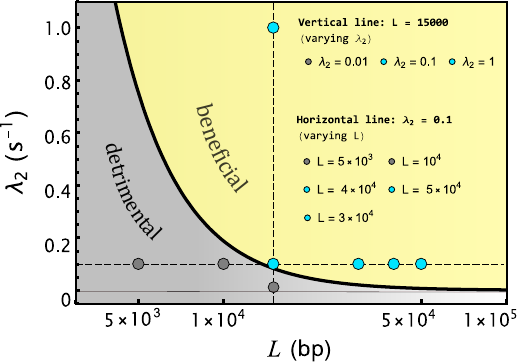}
  \caption{The ``Search Phase" diagram generated from the fluctuation inequality~\eqref{CV-eq} in the ($\lambda_2$,$L$) parameter space. The diagram delineates two distinct regimes: one in which facilitated diffusion enhances the search efficiency and another in which it fails to provide any acceleration. The boundary (solid black curve) separating these regions---the separatrix---is determined by the equality $CV^{2} = 1 + 2 \langle T_{\text{\tiny 3D}} \rangle / \langle T_{\text{\tiny S}} \rangle$, which follows directly from the fluctuation inequality~\eqref{CV-eq}. Parameter combinations above the separatrix correspond to efficient search dynamics with an optimal detachment rate, whereas those below the separatrix yield monotonically increasing search times with no optimality. The horizontal dashed line denotes the fixed reattachment rate $\lambda_2 = 0.1\,\mathrm{s^{-1}}$ , while the vertical dashed line marks the DNA length fixed at $L = 15000 \,\mathrm{bp}$ at which the system crosses the separatrix. The grey and blue points correspond to the different curves shown in Fig.~\ref{fig:mean-diffusion-lambda2-length}: grey points lie in the detrimental regime, where the fluctuation inequality is not satisfied, whereas blue points lie in the beneficial regime, where the inequality is satisfied. Again, the parameters $\epsilon$ and $\tau$ are chosen such that the effective diffusive scale $\epsilon^2/(2\tau)$ lies within the experimentally reported range of 1D diffusion constants, $10^5$-$10^6\,\mathrm{bp^2/s}$~\cite{wang2006single}.}
  \label{fig:phaseplot}
\end{figure}
 
However, if the contribution from 3D excursions becomes dominant, the inequality~\eqref{CV-eq} can be violated. Physically, this situation can arise when the 3D search dynamics are significantly slowed down due to macromolecular crowding in the surrounding medium \cite{zimmerman1991estimation, cayley2004large, dey2019mechanism,  liu2017facilitated, krepel2016mechanism} and thus the slow relocation mechanism hinders the overall search process. 

 To better understand the regimes in which facilitated diffusion becomes beneficial or detrimental respectively, we present a comprehensive phase diagram in the parameter space spanned by $(\lambda_2,\text{DNA length})$ leveraging Eq. (\ref{CV-eq}); see Fig.~\ref{fig:phaseplot}. The phase diagram clearly indicates two regions: facilitated diffusion beneficial, facilitated diffusion detrimental. The separatrix between the two regions can be directly obtained from the \textit{fluctuation inequality}~\eqref{CV-eq} by setting $CV^{2} = 1 + 2 \langle T_{\text{\tiny 3D}} \rangle /  \langle T_{\text{\tiny S}} \rangle$ 
in the phase space of $(\lambda_2,\text{DNA length})$
such that each point along the locus satisfies the above equality. The fluctuation inequality more generally captures how the interplay between sliding and detachment governs an intrinsic optimization principle of facilitated diffusion and furthermore, constructing a practical phase diagram in the relevant parameter space.

\section*{Conclusion}
\label{conclusion}
In this work, we developed a renewal-based framework for intermittent target search on DNA, in which a protein alternates between one-dimensional sliding along the DNA contour, stochastic detachment, three-dimensional excursions, and random rebinding. The formulation builds on the intrinsic renewal structure of the target search process, treating each detachment–reattachment cycle as a stochastic resetting event. This renewal perspective provides an alternative and complementary description to the probability distribution approach employed in Ref.~\cite{coppey2004kinetics}. Within this setting, we reproduced closed expressions for the Laplace-space distribution of the total search time, together with general formulas for its mean and fluctuations.

We then applied the general theory to non-Markovian anomalous sliding dynamics. For sub-diffusive sliding, we found that detachment can strongly regularize sluggish search dynamics by cutting off rare, exceptionally long sliding events. This produces non-monotonic behavior in both the mean total search time and its fluctuations, and can generate an optimal detachment rate. The effect becomes more favorable when rebinding is fast, since the penalty associated with three-dimensional excursions is reduced. In contrast, ordinary diffusive sliding does not generically guarantee such optimality; whether detachment is beneficial. It depends sensitively on the DNA length and the reattachment rate. This observation led to a  central outcome of our analysis which is the identification of a fluctuation-based criterion for search acceleration. We showed that introducing detachment improves the search only when the sliding-time distribution is sufficiently broad, quantified by the condition
\begin{equation*}
     CV^2 > 1 + \frac{2 \langle T_{\text{\tiny 3D}} \rangle}{\langle T_{\text{\tiny S}} \rangle}.
\end{equation*}
This relation clarifies that efficient intermittent search is not controlled by the mean sliding time alone, but by the combined effect of the mean, variability, and the cost of three-dimensional excursions. In particular, a large excursion time makes detachment less favorable, unless the sliding process itself contains sufficiently strong fluctuations. Thus, broad sliding-time distributions emerge as a key statistical feature enabling efficient target search. In addition, we can leverage this inequality to generate a ``Search Phase'' diagram that helps one to identify the parameters that ensure optimality of the search time.


Overall, the present work provides a unified theoretical description connecting intermittent protein-DNA search, stochastic resetting, anomalous sliding dynamics, and fluctuation-controlled search efficiency. The framework can be extended naturally to include additional biological details, such as sequence-dependent binding energies, roadblocks, DNA looping or bending, multiple target sites, and spatially dependent rebinding or hopping events. In the case of multiple target sites, the successful sliding time can be defined as the first-passage time to any one of the targets. The general expressions for mean and fluctuations retain the same structure, while the sliding-time distribution incorporates the number and spatial arrangement of the targets. For a particular target of interest, we can also introduce target-specific probabilities and the associated conditional first-passage-time distributions by extending the current formalism.
Such frontiers may further clarify how structural and dynamical features of DNA regulate target-search efficiency in realistic cellular environments.

Another promising future direction is to relax the assumption of decorrelation between the detachment and reattachment positions. Short 3D excursions or hopping events may return the protein close to its departure site, whereas longer excursions can produce distant relocations, resulting in spatially correlated rebinding. This effect could be incorporated into the present formalism through a conditional rebinding kernel that retains the detachment position as an explicit state variable. Such an extension would make it possible to investigate hopping-mediated excursions, local rebinding, and gene-colocalisation effects ~\cite{kolesov2007gene, pulkkinen2013distance}.

In a recent work by Kondev \textit{et al}, it was argued that many diverse biological processes can be viewed as an exploratory dynamics governed by intrinsic or extrinsic stochasticity \cite{kondev2025biological}. While the perspective puts forward several examples, it was also stated that new mathematical and statistical tools capable of quantifying the interplay between fluctuations, memory, and intermittent dynamics in complex biological systems are very much in need. The close correspondence between exploratory search dynamics and stochastic resetting suggests that renewal theory provides a natural language for describing such processes. We anticipate that the framework developed here will serve as a powerful tool for investigating a broad range of biological search mechanisms, particularly those involving complex, non-Markovian dynamics.

\section*{Author Contributions}

Arnab Pal conceived and designed the research. Jitin Rajoria carried out the theoretical computations, numerical simulations, and analyzed the data. Jitin Rajoria and Arnab Pal wrote the article together. Arnab Pal supervised the entire project.

\section*{Acknowledgments}
We thank Srabanti Chaudhury for fruitful discussion during the initial stages of this work and Rahul Das for valuable discussions. The numerical calculations reported in
this work were carried out on the Nandadevi and Kamet cluster, which are maintained and supported by the Institute of Mathematical Science’s High-Performance Computing Center. AP acknowledges research funding under the scheme
ANRF/ARGM/2025/001623 from ANRF, India and research support from the Department of Science and Technology, India, SERB Start-up Research Grant Number SRG/2022/000080. AP also acknowledges the International Research Project (IRP) titled ``Classical and quantum dynamics in out of equilibrium systems'' by CNRS, France. Finally, we gratefully acknowledge research support from the Department of Atomic Energy, Government of India via Soft Matter Apex projects.

\appendix

\setcounter{equation}{0}
\renewcommand{\theequation}{A\arabic{equation}}
\setcounter{figure}{0}
\renewcommand{\thefigure}{S\arabic{figure}}
\setcounter{section}{0}
\renewcommand{\thesection}{A\arabic{section}}

\section{Appendices}

\subsection{A - Derivation of distribution function for the total search time}
\label{app:distributionfunction}

In model section, we have provided a compact expression for the moment generating function given by Eq.~\eqref{eq:MGF-1D+3D}. In this section, we provide a detailed derivation of the same. We start with Eq.~\eqref{eq: Renewal equation} 
\begin{equation}
    T_{\text{\tiny Tot}} = \min(T_{\text{\tiny S}} , T_{\text{\tiny D}}) + I(T_{\text{\tiny D}} \leq T_{\text{\tiny S}})(T_{\text{\tiny 3D}} + T_{\text{\tiny Tot}}^{'}),
    \label{eq:C1}
\end{equation}
which can be rewritten in the following way
\begin{align}
     T_{\text{\tiny Tot}} =  I(T_{\text{\tiny D}} \leq T_{\text{\tiny S}})\big[(T_{\text{\tiny D}} +T_{\text{\tiny 3D}} + T_{\text{\tiny Tot}}^{'})|T_{\text{\tiny D}} \leq T_{\text{\tiny S}}\big]
     +I(T_{\text{\tiny S}} < T_{\text{\tiny D}}) (T_{\text{\tiny S}}|T_{\text{\tiny S}} < T_{\text{\tiny D}}),
     \label{eq: appendix C Eq for Ttot}
\end{align}
where $I$ is an indicator random variable. $I(z_1 \leq z_2)=1$ when $z_1 \leq z_2$, and zero, otherwise. Performing an average over both the random variables $z_1,z_2$ yields $\langle I(z_1 \leq z_2) \rangle=\text{Prob}(z_1\leq z_2)$, this property will be used later in the derivation. Let us now define the distribution function of the total search time in Laplace space, often denoted as the moment generating function (MGF), in the following way
\begin{align}
    \widetilde{T}_{\text{\tiny Tot}}(\alpha) &= \langle e^{-\alpha \, T_{\text{\tiny Tot}}} \rangle=\int_{0}^{\infty} dt\, e^{-\alpha t } f_{T_{\text{\tiny Tot}}}(t)  .
\end{align}
Substituting Eq.~\eqref{eq: appendix C Eq for Ttot}, we can rewrite the MGF as
\begin{align}
\begin{split}
   \widetilde{T}_{\text{\tiny Tot}}(\alpha) 
   &= \langle e^{-\alpha \big [ I(T_{\text{\tiny D}} \leq T_{\text{\tiny S}})\big[(T_{\text{\tiny D}} +T_{\text{\tiny 3D}} + T_{\text{\tiny Tot}}^{'})|T_{\text{\tiny D}} \leq T_{\text{\tiny S}}\big]\big] }\rangle\\
   &+ \langle e^{-\alpha\big [ I(T_{\text{\tiny S}} < T_{\text{\tiny D}}) (T_{\text{\tiny S}}|T_{\text{\tiny S}} < T_{\text{\tiny D}})\big]} \rangle.
\end{split}
\end{align}

Taking the total expectation and using the property of the indicator functions, we can rewrite the above expression in the following way
\begin{align}
\begin{split}
\widetilde{T}_{\text{\tiny Tot}}(\alpha)
& = \text{Prob}(T_{\text{\tiny D}} \le T_{\text{\tiny S}})
   \left[
      \langle e^{-\alpha \left[ (T_{\text{\tiny D}} +T_{\text{\tiny 3D}} + T_{\text{\tiny Tot}}^{'})|T_{\text{\tiny D}} \leq T_{\text{\tiny S}} \right] }\rangle \right]\\
&+ \text{Prob} (T_{\text{\tiny S}} < T_{\text{\tiny D}})
   \langle e^{-\alpha \left( T_{\text{\tiny S}} \mid T_{\text{\tiny S}} < T_{\text{\tiny D}} \right)} \rangle .
\end{split}
\label{eq: appendix C before conditional times}
\end{align}
Before proceeding further, it will be useful to recall 
the conditional times defined in the main text. As discussed there, the quantities $T_{\text{\tiny S}}$ and $T_{\text{\tiny D}}$ appearing in the Eq.~\eqref{eq: Renewal equation} are implicitly conditioned on the events $T_{\text{\tiny S}} < T_{\text{\tiny D}}$ and $T_{\text{\tiny D}} \leq T_{\text{\tiny S}}$ respectively. For brevity, we have adopted the following compact notation:
\begin{align}
T_{\text{\tiny{S}}}^{\text{c}} &\equiv \{\, T_{\text{\tiny S}} \mid T_{\text{\tiny S}} < T_{\text{\tiny D}} \,\}, \\
T_{\text{\tiny{D}}}^{\text{c}}   &\equiv \{\, T_{\text{\tiny D}} \mid T_{\text{\tiny D}} \leq T_{\text{\tiny S}} \,\}.
\end{align}
 Using these definitions and further utilizing the property that $T_{\text{\tiny Tot}}^{'}$ is an identical \& independent copy of $T_{\text{\tiny Tot}}$ from a different trial so that $\langle e^{-\alpha  T_{\text{\tiny Tot}}' }\rangle =\langle e^{-\alpha  T_{\text{\tiny Tot}} }\rangle $ and consequently, is independent of  $T_{\text{\tiny D}}^{\text{c}}$ and $T_{\text{\tiny 3D}}$, we rewrite Eq.~\eqref{eq: appendix C before conditional times} in the following way
\begin{align}
\begin{split}
    \widetilde{T}_{\text{\tiny Tot}}(\alpha)
& = \text{Prob}(T_{\text{\tiny D}} \le T_{\text{\tiny S}})
   \left[
      \langle e^{-\alpha T_{\text{\tiny{D}}}^{\text{c}}} \rangle  \langle e^{-\alpha T_{\text{\tiny 3D}}  }\rangle \langle e^{-\alpha  T_{\text{\tiny Tot}}' }\rangle \right]\\
&+ \text{Prob} (T_{\text{\tiny S}} < T_{\text{\tiny D}})
   \langle e^{-\alpha T_{\text{\tiny{S}}}^{\text{c}}} \rangle,
   \end{split}
\end{align}
Recalling $\text{Prob}(T_{\text{\tiny S}} < T_{\text{\tiny D}}) = q$ from Eq. (\ref{Success Probability}), together with the definitions of the Laplace-space distribution functions for the various times, we arrive at the following expression
 \begin{align}
     \widetilde{T}_{\text{\tiny Tot}}(\alpha) = q \widetilde{T}_{\text{\tiny S}}^{\text{c}}(\alpha) + (1-q)\big[\widetilde{T}_{\text{\tiny D}}^{\text{c}}(\alpha)  \widetilde{T}_{\text{\tiny 3D}}(\alpha) \widetilde{T}_{\text{\tiny Tot}}(\alpha)\big],
 \end{align}
 which can be rearranged to finally obtain

\begin{equation}
     \widetilde{T}_{\text{\tiny Tot}}(\alpha) = \frac{q \hspace{0.1cm}\widetilde{T}_{\text{\tiny S}}^{\text{c}}(\alpha)}{\big[1-(1-q)\hspace{0.1cm}\widetilde{T}_{\text{\tiny D}}^{\text{c}}(\alpha)\widetilde{T}_{\text{\tiny 3D}}(\alpha)\big]},
     \label{eq: appendix dist}
\end{equation}
which was announced in the model section of the main text as in Eq.~(\ref{eq:MGF-1D+3D}). This expression for the MGF is extremely useful to compute the mean and higher order of moments in search time. In addition, it can also provide insights to the large time asymptotics for the search time density by doing a small $\alpha \to 0$ expansion.

\subsection{B - Average number of detachment events}
\label{app:geometric-N}

In this appendix, we derive the mean number of detachment events before the target is found. In each DNA-bound search attempt, the protein either finds the target before detachment with probability
\begin{align}
    q=\text{Prob}(T_{\text{\tiny S}}<T_{\text{\tiny D}}),
\end{align}
or detaches before finding the target with probability $1-q$. Since every reattachment renews the search process, successive attempts are statistically independent and have the same success probability $q$.

Let $N$ denote the number of detachment events before the first successful target-finding event. Thus, $N=0$ means that the protein finds the target in the first sliding attempt, $N=1$ means that it detaches once and then succeeds in the next attempt, and so on. Therefore, the probability of observing exactly $n$ detachment events before success is
\begin{align}
    \text{Prob}(N=n)=(1-q)^n q, \qquad n=0,1,2,\ldots .
    \label{eq:geometric-detachment-number}
\end{align}
This is the geometric distribution for the number of failures before the first success. The mean number of detachment events is then
\begin{align}
    \langle N\rangle
    &= \sum_{n=0}^{\infty} n\,(1-q)^n q = \frac{1-q}{q}. 
\end{align}

Thus, the average number of detachment--reattachment cycles before the target is found is controlled only by the success probability $q$ of a single DNA-bound search attempt. For completeness, the variance of this geometric random variable is
\begin{align}
    \sigma_N^2 = \frac{1-q}{q^2}.
    \label{eq:variance-detachment-number-geometric}
\end{align}

\subsection{C - Derivation for fluctuations in terms of standard deviation}
\label{app:standarddeviation}

This appendix provides important steps to calculate an expression for the standard deviation of the total search time $T_{\text{\tiny Tot}}$. The standard deviation of the total search time is given by 
\begin{align}
    \sigma_{\tiny{{\text{\tiny Tot}}}} = \left[\langle T_{\text{\tiny Tot}}^2 \rangle - \langle T_{\text{\tiny Tot}}\rangle^2\right]^{1/2},
    \label{eq: sigma-appendix}
\end{align}
which requires formal expressions of the first and second moment. In general, $n$-th order moment can be extracted from
\begin{align}
    \langle T_{\text{\tiny Tot}}^{n} \rangle = \left.(-1)^{n} \frac{d^n \widetilde{T}_{\text{\tiny Tot}}(\alpha)}{d\alpha^n}\right|_{\alpha=0},
    \label{eq: appendix MGF to moments}
\end{align}
where the MGF, given by Eq~\eqref{eq: appendix dist}, has been derived in Appendix A. Differentiating  Eq.~\eqref{eq: appendix dist} once and taking $\alpha {\rightarrow} 0$, with the identification that 
\begin{align}
    \langle \min(T_{\text{\tiny S}}, T_{\text{\tiny D}}) \rangle=q \langle T_{\text{\tiny S}}^{\text{c}} \rangle + (1-q) \langle T_{\text{\tiny D}}^{\text{c}} \rangle,
\end{align}
we recover,
\begin{align}
    \langle T_{\text{\tiny Tot}} \rangle = \frac{\langle \min(T_{\text{\tiny S}} , T_{\text{\tiny D}}) \rangle}{q} + \frac{(1-q) \langle T_{\text{\tiny 3D}} \rangle }{q}
    \label{eq: average Tot time first equation-appendix}.
\end{align}

Using $\langle N\rangle=(1-q)/q$, this can equivalently be written as
\begin{align}
    \langle T_{\text{\tiny Tot}} \rangle
    = \left(1+\langle N\rangle\right)\langle \min(T_{\text{\tiny S}},T_{\text{\tiny D}})\rangle
    + \langle N\rangle\langle T_{\text{\tiny 3D}}\rangle.
    \label{eq: average Tot time N appendix}
\end{align}

Now, we differentiate twice and and take $\alpha {\rightarrow} 0$, with the identification that $q \langle (T_{\text{\tiny S}}^{\text{c}})^2 \rangle + (1-q) \langle (T_{\text{\tiny D}}^{\text{c}})^2 \rangle$ is equivalent to $\langle \min(T_{\text{\tiny S}}, T_{\text{\tiny D}})^2 \rangle$ so that
\begin{align}
    \langle T_{\text{\tiny Tot}}^2 \rangle &= \frac{\langle \min(T_{\text{\tiny S}} , T_{\text{\tiny D}})^2\rangle}{q}+ \frac{2(1-q) }{q^2}\langle T_{\text{\tiny 3D}} \rangle \langle T_{\text{\tiny{D}}}^{\text{c}}\rangle
    + \frac{1-q}{q} \left[\langle T_{\text{\tiny 3D}}^2\rangle + 2 \langle T_{\text{\tiny 3D}}\rangle^2\frac{1-q}{q}\right] \\
    &+ \frac{2(1-q) }{q^2}  \langle \min(T_{\text{\tiny S}} , T_{\text{\tiny D}}) \rangle\left[\langle T_{\text{\tiny 3D}} \rangle + \langle T_{\text{\tiny{D}}}^{\text{c}}\rangle\right],
    \label{eq: second moment-appendix}
\end{align}

Using $\langle N\rangle=(1-q)/q$ and $\sigma_N^2=(1-q)/q^2$, the same expression becomes
\begin{align}
    \langle T_{\text{\tiny Tot}}^2 \rangle
    &= \left(1+\langle N\rangle\right)\langle \min(T_{\text{\tiny S}},T_{\text{\tiny D}})^2\rangle
    + \langle N\rangle\left[\langle T_{\text{\tiny 3D}}^2\rangle
    +2\langle N\rangle\langle T_{\text{\tiny 3D}}\rangle^2\right] \nonumber\\
    &\quad + 2\sigma_N^2\left\{
    \langle T_{\text{\tiny 3D}}\rangle\langle T_{\text{\tiny D}}^{\text{c}}\rangle
    + \langle \min(T_{\text{\tiny S}},T_{\text{\tiny D}})\rangle
    \left[\langle T_{\text{\tiny 3D}}\rangle+\langle T_{\text{\tiny D}}^{\text{c}}\rangle\right]
    \right\}.
    \label{eq: second moment N appendix}
\end{align}
which was announced in the main text. So far, most of these expressions remain formal. Although they are useful for theoretical computation, for practical purposes, we need to connect those with the various time-densities which are experimentally measurable observables. This is done in the next appendix .

\subsection{D - Connecting the average quantities with the time-densities}
\label{app:allaverageswithdistribution}
In here, we show how to connect the observables with the accessible time-densities. For instance, $q=\text{Prob}(T_{\text{\tiny S}} < T_{\text{\tiny D}})$ can be written either of the following way based on the order of conditioning for the random times
\begin{align}
    q &= \int_{0}^{\infty} \text{Prob}(T_{\text{\tiny S}} < t) f_{T_{\text{\tiny D}}}(t) dt=\int_{0}^{\infty}  \int_{0}^{t}dt'f_{T_{\text{\tiny S}}}(t') f_{T_{\text{\tiny D}}}(t)dt,\\
    &=\int_{0}^{\infty} \text{Prob}(T_{\text{\tiny D}} > t) f_{T_{\text{\tiny S}}}(t)dt=\int_{0}^{\infty} \int_t^\infty dt' f_{T_{\text{\tiny D}}}(t') f_{T_{\text{\tiny S}}}(t)dt.
\end{align}

To calculate the average conditional times, we first write the conditional densities corresponding to  two times. The density of the conditional detachment time $T_{\text{\tiny D}}^{\text{c}}$, conditioned on detachment occurring before successful sliding, is
\begin{align}
    f_{T_{\text{\tiny D}}}^{\text{c}}(t)
    = \frac{f_{T_{\text{\tiny D}}}(t)\,\text{Prob}(T_{\text{\tiny S}}>t)}{\text{Prob}(T_{\text{\tiny D}}\leq T_{\text{\tiny S}})}
    = \frac{f_{T_{\text{\tiny D}}}(t)}{1-q} \int_{t}^{\infty} f_{T_{\text{\tiny S}}}(t^{'})dt^{'}.
    \label{eq: cond dis detachment}
\end{align}
Similarly, the density of the conditional successful sliding time $T_{\text{\tiny S}}^{\text{c}}$, conditioned on successful sliding occurring before detachment, is
\begin{align}
    f_{T_{\text{\tiny S}}}^{\text{c}}(t)
    = \frac{f_{T_{\text{\tiny S}}}(t)\,\text{Prob}(T_{\text{\tiny D}}>t)}{\text{Prob}(T_{\text{\tiny S}}< T_{\text{\tiny D}})}
    = \frac{f_{T_{\text{\tiny S}}}(t)}{q} \int_{t}^{\infty} f_{T_{\text{\tiny D}}}(t^{'})dt^{'}.
    \label{eq: cond dis sliding}
\end{align}
Using these densities, the average conditional detachment time can be written as
\begin{align}
    \langle T_{\text{\tiny D}}^{\text{c}}\rangle &= \int_{0}^{\infty}\, dt~ t \, f_{T_{\text{\tiny D}}}^{\text{c}}(t)
    = \frac{1}{1-q}\int_{0}^{\infty} dt ~t \, f_{T_{\text{\tiny D}}}(t)\int_{t}^{\infty} f_{T_{\text{\tiny S}}}(t^{'})dt^{'}.
    \label{eq:appendix_avg_det_time}
\end{align}
Extraction of the higher moments also follows the same procedure. A similar expression can be written for the average conditional successful sliding time as
 \begin{align}
        \langle T_{\text{\tiny S}}^{\text{c}}\rangle = \int_{0}^{\infty}\, dt~ t \, f_{T_{\text{\tiny S}}}^{\text{c}}(t) 
    = \frac{1}{q}\int_{0}^{\infty} dt ~t \, f_{T_{\text{\tiny S}}}(t)\int_{t}^{\infty} f_{T_{\text{\tiny D}}}(t^{'})dt^{'}.
    \label{eq:appendix_avg_sliding_time}
 \end{align}
Our next goal is to compute the quantities associated with the minimum of the two times $T_{\text{\tiny S}}$ and $T_{\text{\tiny D}}$. To find the average of $\min(T_{\text{\tiny S}}, T_{\text{\tiny D}})$ and $\min(T_{\text{\tiny S}}, T_{\text{\tiny D}})^2$, we first evaluate the probability distribution of minimum. We utilize the concept of probability theory to find the distribution of a random variable. The distribution is given below
\begin{align}
    f_{\min}(t)= \text{Prob}\left(\min(T_{\text{\tiny S}}, T_{\text{\tiny D}})=t \right) = \frac{d F_{\min}(t)}{dt},
    \label{eq: appendix CDF to dist}
\end{align}
where $F_{\min}(t)$ is the cumulative distribution function which is defined in the following way
\begin{align}
     F_{\min}(t) = \text{Prob}(\min(T_{\text{\tiny S}}, T_{\text{\tiny D}}) \leq t).
\end{align}
This can be evaluated using the following steps assuming  $T_{\text{\tiny S}}$ and $T_{\text{\tiny D}}$ are independent so that
\begin{align}
    \begin{split}
        F_{\min}(t) &=   1- \text{Prob}(\min(T_{\text{\tiny S}}, T_{\text{\tiny D}})> t)\\
       &= 1-\text{Prob}(T_{\text{\tiny S}} > t , T_{\text{\tiny D}} > t)\\
       &= 1- \text{Prob}(T_{\text{\tiny S}} > t) \, \text{Prob}(T_{\text{\tiny D}} > t).\\
    \end{split}
\end{align}
Consequently, the probability distribution function attains the following form
\begin{align}
    f_{\min}(t) = \text{Prob}(T_{\text{\tiny S}} > t)\,f_{T_{\text{\tiny D}}}(t) + \text{Prob}(T_{\text{\tiny D}} > t)\,f_{T_{\text{\tiny S}}}(t).
\end{align}
Finally, any moment of $\min(T_{\text{\tiny S}}, T_{\text{\tiny D}})$ can be evaluated by using this probability distribution function. The general form is given below
\begin{align}
    \langle \min(T_{\text{\tiny S}}, T_{\text{\tiny D}})^{n} \rangle = \int_{0}^{\infty} t^{n}\,&\big[\text{Prob}(T_{\text{\tiny S}} > t)\,f_{T_{\text{\tiny D}}}(t)
    + \text{Prob}(T_{\text{\tiny D}} > t)\,f_{T_{\text{\tiny S}}}(t)\big]\,dt,
    \label{min-gen}
\end{align}
where $\text{Prob}(T_{\text{\tiny S}} > t) = \int_{t}^{\infty} f_{T_{\text{\tiny S}}}(t')\,dt'$ and $\text{Prob}(T_{\text{\tiny D}} > t) = \int_{t}^{\infty} f_{T_{\text{\tiny D}}}(t')\,dt'$. All four quantities are calculated for arbitrary time density functions $f_{T_{\text{\tiny S}}}(t)$ and $f_{T_{\text{\tiny D}}}(t)$.

\subsection{E - The specific form of probabilities and averages for the exponentially distributed detachments}
\label{app:resultsfordiffusion}
 We now consider the case where the detachment time is assumed to follow an exponential distribution, i.e., $f_{T_{\text{\tiny D}}}(t) = \lambda_1\,e^{-\lambda_1\,t}$. In that case, the observables reduce to much simpler forms. Namely, the success probability $q$ becomes the Laplace transform of the successful sliding time distribution
\begin{align}
    q = \int_{0}^{\infty} \text{Prob}(T_{\text{\tiny S}} < t) \lambda_1\,e^{-\lambda_1\,t}\,dt
    = \int_{0}^{\infty} f_{T_{\text{\tiny S}}}(t)\,e^{-\lambda_1\,t}\,dt = \widetilde{T}_{\text{\tiny S}}(\lambda_1),
    \label{eqapp:q-der}
\end{align}
where we have used the definition of the probability distribution in terms of CDF from Eq.~\eqref{eq: appendix CDF to dist}. The average conditional detachment time, following Eqs.~\eqref{eq:appendix_avg_det_time} and~\eqref{eq: cond dis detachment}, can be rewritten in the following way
\begin{align}
\begin{split}
   \langle T_{\text{\tiny{D}}}^{\text{c}}\rangle &= \int_{0}^{\infty} t\, \bigg[\frac{ \lambda_1\,e^{-\lambda_1\,t}\int_{t}^{\infty} f_{\tiny T_{\text{\tiny S}}}(t^{'})dt^{'} }{\text{Prob}(T_{\text{\tiny D}}\leq T_{\text{\tiny S}})}\bigg]\,dt,
\end{split}
\end{align}
where the denominator is simply $1-q$, as discussed previously. Therefore, $\text{Prob}(T_{\text{\tiny D}}\leq T_{\text{\tiny S}})=1-\widetilde{T}_{\text{\tiny S}}(\lambda_1)$. We  perform integration by parts and use $\int_{0}^{\infty}t\, e^{-\lambda_1\,t}\,f_{T_{\text{\tiny S}}}(t)\,dt=-d \widetilde{T}_{\text{\tiny S}}(\lambda_1)/d\lambda_1$ along with $\frac{d }{dt}\int_{t}^{\infty} f_{\tiny T_{\text{\tiny S}}}(t^{'})dt^{'}= -f_{\tiny T_{\text{\tiny S}}}(t)$ so that
\begin{align}
    \langle T_{\text{\tiny{D}}}^{\text{c}}\rangle = \frac{1}{\lambda_1} + \frac{1}{1-\widetilde{T}_{\text{\tiny S}}(\lambda_1)} \frac{d \widetilde{T}_{\text{\tiny S}}(\lambda_1)}{d\lambda_1}.
\end{align}
Similarly, we find the mean conditional sliding time to be
\begin{align}
    \langle T_{\text{\tiny S}}^{\text{c}}\rangle  = - \frac{d\,\ln \widetilde{T}_{\text{\tiny S}}(\lambda_1)}{d\,\lambda_1}.
\end{align}
Substituting these expressions in Eq. (\ref{min-gen}), we find
\begin{align}
    \langle \min(T_{\text{\tiny S}} , T_{\text{\tiny D}}) \rangle = \frac{1-\widetilde{T}_{\text{\tiny S}}(\lambda_1)}{\lambda_1},
\end{align}
and
\begin{align}
    \langle \min(T_{\text{\tiny S}} , T_{\text{\tiny D}})^2 \rangle = \frac{2}{\lambda_1^2} - \frac{2}{\lambda_1^2}\widetilde{T}_{\text{\tiny S}}(\lambda_1) + \frac{2}{\lambda_1} \frac{d\widetilde{T}_{\text{\tiny S}}(\lambda_1)}{d\lambda_1}.
\end{align}
Further assuming the 3D excursion events to be rate processes in the case of facilitated diffusion, we find 
 
\begin{align}
        \sigma_{\text{\tiny Tot}}^2 &= \frac{1- \widetilde{T}_{\text{\tiny S}}(\lambda_1)^2}{ \widetilde{T}_{\text{\tiny S}}(\lambda_1)^2}\left(\frac{1}{\lambda_1^2}+ \frac{1}{\lambda_2^2}\right)
        + \frac{1- \widetilde{T}_{\text{\tiny S}}(\lambda_1)}{ \widetilde{T}_{\text{\tiny S}}(\lambda_1)^2}\frac{2}{\lambda_1 \lambda_2}
        +  \frac{2}{\widetilde{T}_{\text{\tiny S}}(\lambda_1)^2} \left(\frac{1}{\lambda_1}+ \frac{1}{\lambda_2}\right) \frac{d \widetilde{T}_{\text{\tiny S}}(\lambda_1)}{d \lambda_1},
        \label{eq: appendix var for FD}
\end{align}
where we have assumed the mean time in a 3D excursion to be $1/\lambda_2$, and $\langle T_{\text{\tiny 3D}}^2\rangle=2/\lambda_2^2$ 
followed by  $\widetilde{T}_{\text{\tiny S}}(\lambda_1)$ from Eq.~\eqref{Eq: Laplace transform for FD}, which reads
\begin{align}
    \widetilde{T}_{\text{\tiny S}}(\lambda_1)
    = \frac{\tanh\left(\beta_{\lambda_1}L\right)+\tanh\left(\beta_{\lambda_1}R\right)}{\beta_{\lambda_1}(L+R)}.
\end{align}
Thus, the fluctuation of the total search time is obtained by substituting this expression and its derivative with respect to $\lambda_1$ into Eq.~\eqref{eq: appendix var for FD}.

\subsection{F - Calculation of the survival probability for the sub-diffusive sliding dynamics}
\label{app:subdiffusive-survival}

In this appendix, we provide the calculation of the Laplace-transformed survival probability used in the sub-diffusive analysis. We start from the Laplace-space differential equation
\begin{align}
    \frac{d^{2} \widetilde{P}(x,\alpha|x_0)}{dx^2} - \frac{2\,\alpha}{\epsilon^2\widetilde{M}(\alpha)}\widetilde{P}(x,\alpha|x_0) = -\frac{2\,\delta(x-x_0)}{\epsilon^2\widetilde{M}(\alpha)},
    \label{eq:appendix-subdiffusion-laplace}
\end{align}
which follows from Eq.~\eqref{eq:subdiffusion-1D} after Laplace transformation in time. We define $\beta_{\alpha}^2 = \frac{2\alpha}{\epsilon^2\widetilde{M}(\alpha)}
$. Then, for $x\neq x_0$, Eq.~\eqref{eq:appendix-subdiffusion-laplace} reduces to
\begin{align}
    \frac{d^2 \widetilde{P}(x,\alpha|x_0)}{dx^2} - \beta_{\alpha}^2\widetilde{P}(x,\alpha|x_0)=0.
\end{align}
We solve this equation separately in the two regions $0\leq x<x_0$ and $x_0<x\leq R$:
\begin{align}
    \widetilde{P}_{\rm I}(x,\alpha|x_0) &= A e^{\beta_{\alpha} x}+B e^{-\beta_{\alpha} x}, \qquad 0\leq x<x_0, \\
    \widetilde{P}_{\rm II}(x,\alpha|x_0) &= C e^{\beta_{\alpha} x}+D e^{-\beta_{\alpha} x}, \qquad x_0<x\leq R.
\end{align}
The absorbing boundary condition at $x=0$ gives
\begin{align}
    \widetilde{P}_{\rm I}(0,\alpha|x_0)=0 \quad \Rightarrow \quad A+B=0,
\end{align}
and the reflecting boundary condition at $x=R$ gives
\begin{align}
    \left.\frac{d\widetilde{P}_{\rm II}}{dx}\right|_{x=R}=0 \quad \Rightarrow \quad C e^{\beta_{\alpha} R}-D e^{-\beta_{\alpha} R}=0.
\end{align}
At the source point $x=x_0$, the propagator is continuous,
\begin{align}
    \widetilde{P}_{\rm I}(x_0,\alpha|x_0)=\widetilde{P}_{\rm II}(x_0,\alpha|x_0),
\end{align}
while integration of Eq.~\eqref{eq:appendix-subdiffusion-laplace} across an infinitesimal interval around $x_0$ yields the jump condition
\begin{align}
    \left.\frac{d\widetilde{P}_{\rm II}}{dx}\right|_{x=x_0} - \left.\frac{d\widetilde{P}_{\rm I}}{dx}\right|_{x=x_0} = -\frac{2}{\epsilon^2\widetilde{M}(\alpha)}.
\end{align}
Solving these four equations for the four constants, the final result can be written in the compact form
\begin{align}
    \widetilde{P}_{\rm I}(x,\alpha|x_0)
    &= \frac{2\,\sinh(\beta_{\alpha} x)\cosh[\beta_{\alpha}(R-x_0)]}
    {\beta_{\alpha}\epsilon^2\widetilde{M}(\alpha)\cosh(\beta_{\alpha} R)},
    \qquad 0\leq x<x_0,
    \label{eq:appendix-piecewise-propagator-I}
    \\
    \widetilde{P}_{\rm II}(x,\alpha|x_0)
    &= \frac{2\,\sinh(\beta_{\alpha} x_0)\cosh[\beta_{\alpha}(R-x)]}
    {\beta_{\alpha}\epsilon^2\widetilde{M}(\alpha)\cosh(\beta_{\alpha} R)},
    \qquad x_0<x\leq R.
    \label{eq:appendix-piecewise-propagator-II}
\end{align}
The Laplace-transformed survival probability is then obtained by integrating the propagator over the allowed interval:
\begin{align}
    \widetilde{Q}(x_0,\alpha) = \int_{0}^{R} dx\,\widetilde{P}(x,\alpha|x_0)
    = \int_{0}^{x_0} dx\,\widetilde{P}_{\rm I}(x,\alpha|x_0) + \int_{x_0}^{R} dx\,\widetilde{P}_{\rm II}(x,\alpha|x_0).
\end{align}
Substituting Eq.~\eqref{eq:appendix-piecewise-propagator-I} and Eq.~\eqref{eq:appendix-piecewise-propagator-II}, and performing the two integrals, we obtain
\begin{align}
    \widetilde{Q}(x_0,\alpha)
    &= \frac{2}{\beta_{\alpha}^2\epsilon^2\widetilde{M}(\alpha)\cosh(\beta_{\alpha} R)}\Big[\cosh(\beta_{\alpha} R)-\cosh\big(\beta_{\alpha}(R-x_0)\big)\Big] \\
    &= \frac{1}{\alpha}\bigg[1-\frac{\cosh\big(\beta_{\alpha}(R-x_0)\big)}{\cosh(\beta_{\alpha} R)}\bigg], \qquad 0\leq x_0\leq R,
\end{align}
where in the last step we used the definition of $\beta$. The calculation for the branch $-L\leq x_0\leq 0$ is entirely analogous, and the direct result is
\begin{align}
    \widetilde{Q}(x_0,\alpha)=\frac{1}{\alpha}\bigg[1-\frac{\cosh\big(\beta_{\alpha}(L+x_0)\big)}{\cosh(\beta_{\alpha} L)}\bigg], \qquad -L\leq x_0\leq 0.
\end{align}
Combining the two branches yields the expression quoted in the main text.

\subsection{G - Derivation of the \textit{fluctuation inequality}}
\label{app:$CV$-relation}
In this section, we provide a derivation for the fluctuation inequality~\eqref{CV-eq}, as follows
\begin{equation*}
     CV^2 > 1 + \frac{2 \langle T_{\text{\tiny 3D}} \rangle}{\langle T_{\text{\tiny S}} \rangle}. 
\end{equation*}
To this end, we begin with the inequality as discussed in the main text in Eq. (\ref{eq:  first inequality})
\begin{equation}
    \langle T_{\text{\tiny Tot}}(\delta\lambda_1\rightarrow0) \rangle < \langle T_{\text{\tiny Tot}}(\lambda_1=0) \rangle,
    \label{eq:A1}
\end{equation}
where $\langle T_{\text{\tiny Tot}}(\lambda_1=0)\rangle$ is the total search time without any detachment and  therefore, it equates to $\langle T_{\text{\tiny S}} \rangle$. 
To compute $\langle T_{\text{\tiny Tot}}(\delta\lambda_1\rightarrow0) \rangle$, which is the average total search time when a very small detachment rate $\delta\lambda$ is introduced, we do a linear response expansion of Eq.~\eqref{eq: Mean time after exponential dist} to find
\begin{equation}
    \langle T_{\text{\tiny Tot}}(\delta\lambda) \rangle  = \left[ ( \widetilde{T}_{\text{\tiny S}}(\delta\lambda))^{-1} -1 \right] \left( \frac{1}{\delta\lambda} + \langle T_{\text{\tiny 3D}} \rangle \right),
    \label{eq:A2}
\end{equation}
where $\widetilde{T}_{\text{\tiny S}}(\delta\lambda)$ is the Laplace transform of the sliding time distribution $f_{T_{\text{\tiny S}}}(t|x_0)$, i.e., $\widetilde{T}_{\text{\tiny S}}(\delta\lambda) = \int_{0}^{\infty} e^{-\delta\lambda \hspace{0.1cm}t}f_{T_{\text{\tiny S}}}(t|x_0)~dt$, which can be expanded again using a Taylor's series to find  
\begin{equation}
        \widetilde{T}_{\text{\tiny S}}(\delta\lambda) = 1 - (\delta\lambda) \langle T_{\text{\tiny S}} \rangle + \frac{(\delta\lambda)^2}{2!} \langle T_{\text{\tiny S}}^2\rangle + O(\delta\lambda^3)+\cdots
\end{equation}
Substituting the above expansion into Eq. (\ref{eq:A2}) leads to the following expression for the mean time in the presence of an infinitesimal detachment rate
\begin{align}
     \langle T_{\text{\tiny Tot}}(\delta\lambda) \rangle \approx  \langle T_{\text{\tiny S}} \rangle + \delta\lambda \left[\langle T_{\text{\tiny S}} \rangle^2 - \frac{\langle T_{\text {\tiny S}}^2 \rangle}{2}+ \langle T_{\text{\tiny S}} \rangle \langle T_{\text{\tiny 3D}} \rangle \right],
\end{align}
where we have neglected the higher-order term, i.e., $O(\delta\lambda^2)$ and so on. 
Substituting the above expression into the inequality \eqref{eq:A1}, we find
\begin{align}
     \langle T_{\text{\tiny S}} \rangle^2- \frac{\langle T_{\text{\tiny S}}^2 \rangle}{2}+ \langle T_{\text{\tiny S}} \rangle \langle T_{\text{\tiny 3D}} \rangle<0.
\end{align}
After a simple rearrangement of terms, we can write 
\begin{equation}
    \frac{\langle T_{\text{\tiny S}}^2 \rangle - \langle T_{\text{\tiny S}}\rangle^2}{\langle T_{\text{\tiny S}} \rangle^2} > 1 + \frac{2 \langle T_{\text{\tiny 3D}} \rangle}{\langle T_{\text{\tiny S}} \rangle},
\end{equation}
where the quantity on the left hand side can be identified as $CV^2$ so that we arrive at inequality~\eqref{CV-eq}. This concludes the derivation.





\bibliography{alinference}

\end{document}